\documentclass[journal]{IEEEtran}
\IEEEoverridecommandlockouts 

\newcommand{\cmark}{\raisebox{0.12ex}{\scalebox{1.35}{\ding{51}}}}

\usepackage[table]{xcolor}

\usepackage{hhline}
\usepackage{colortbl}
\usepackage{centernot}
\usepackage{pbox}
\usepackage{amsmath}
\usepackage{amsfonts}
\usepackage{url}
\usepackage{bm}
\usepackage{comment}
\usepackage{graphicx}
\usepackage{subfig}
\usepackage{epstopdf}
\usepackage{multirow}
\usepackage{color}
\usepackage{tabu}
\usepackage{mdframed}
\usepackage{syntax}
\usepackage{fancyvrb}

\usepackage[ruled,linesnumbered,algo2e]{algorithm2e}
\usepackage[noend]{algpseudocode}
\usepackage{algorithmicx}
\usepackage{algpseudocode}
\usepackage{paralist}
\usepackage{stmaryrd}
\usepackage{tikz}
\usepackage[referable]{threeparttablex}
\usepackage{tabularx}
\usepackage{booktabs}
\usepackage{array}
\usepackage{fancyhdr}
\usepackage{float}
\usepackage{xspace}
\usepackage{pifont}
\usepackage{balance}
\usepackage{xcolor}

\usepackage{tablefootnote}
\usepackage[normalem]{ulem}

\usepackage{tikz}
\usepackage{xcolor}

\usepackage{graphicx}
\usepackage{adjustbox}

\usepackage{float}

\newfloat{figtab}{htb}{fgtb}
\makeatletter
  \newcommand\figcaption{\def\@captype{figure}\caption}
  \newcommand\tabcaption{\def\@captype{table}\caption}
\makeatother

\definecolor{princetonorange}{RGB}{255,143,0}

\newcommand{\new}[1]{\textcolor{black}{#1}}

\definecolor{lightgreen}{RGB}{198, 224, 183}

\definecolor{lightred}{RGB}{240, 205, 176}
\definecolor{gg}{RGB}{0, 129, 35}

\usepackage{bbding}
\usepackage{cleveref}
\usepackage{cite}
\begin{document}


\setcounter{page}{1}
\twocolumn

\title{\new{AssertLLM-Agent: From LLM-based Assertion Generation to Agentic Verification Improvement}}

\author{Wenji Fang$^{\dagger}$,~\IEEEmembership{Graduate Student Member,~IEEE,} Yuchao Wu$^{\dagger}$, Zhiyuan Yan$^{\dagger}$, Mengming Li, Min Li, \\ Shang Liu, Junxian He, Fengbin Tu, Hongce Zhang,~\IEEEmembership{Member,~IEEE,} Zhiyao Xie$^{\ast}$,~\IEEEmembership{Member,~IEEE}
\thanks{ 
Manuscript received XXXX; revised XXXX; accepted XXXX. Date of publication XXXX; date of current version XXXX.
This work is ... \emph{(Corresponding author: Zhiyao Xie.)}
}
\thanks{$^{\ast}$Equal Contribution. $^{\dagger}$ Corresponding Author.}
\thanks{Wenji Fang, Yuchao Wu, Mengming Li, Shang Liu, Junxian He, Fengbin Tu, and Zhiyao Xie are with the Department of Electronic and Computer Engineering at the Hong Kong University of Science and Technology, Hong Kong SAR (email:\{wfang838, ywu092, sliudx\}@connect.ust.hk, junxianh@cse.ust.hk, \{fengbintu, eezhiyao\}@ust.hk).}
\thanks{Zhiyuan Yan and Hongce Zhang are with the Microelectronics Thrust, Function Hub at the Hong Kong University of Science and Technology (Guangzhou), Guangzhou 511458, China (email: zyan760@connect.hkust-gz.edu.cn, hongcezh@hkust-gz.edu.cn).}
\thanks{Min Li is with School of Integrated Circuit, Southeast University, Nanjing 210096, China (email: min.li@seu.edu.cn).} 
}


\markboth{}%
{}

\maketitle

\begin{abstract}
\new{
Recent advances in large language models (LLMs) have enabled automatic generation of SystemVerilog Assertions (SVAs) from design specifications. However, practical formal verification closure requires iterative improvement of verification quality rather than assertion generation alone, motivating a shift from LLM-based correct assertion generation to agentic verification-quality improvement. In this work, we present \textit{AssertLLM-Agent}, a self-improving agentic framework for formal property verification. The framework combines an agentic verification workflow with trajectory-based skill learning: the workflow iteratively performs testplan generation, SVA synthesis, and evaluation-driven refinement using formal property verification, coverage analysis, and mutation testing as feedback, while the skill-learning module distills successful trajectories into reusable testplan and SVA skills. Together, these components transform assertion generation into a continual verification improvement process that improves verification quality and accumulates verification expertise over time.
We evaluate AssertLLM-Agent on 20 specifications with diverse design types and scales. For pre-RTL assertion generation, the framework achieves 84\% FPV pass rate and 88\% COI coverage. For post-RTL verification improvement, it achieves 100\% FPV pass rate, 95\% COI coverage, 76\% proof coverage, 73\% formal coverage, and 92\% mutation kill rate on average. These results demonstrate the effectiveness of formal-tool feedback, structured verification planning, and reusable verification knowledge for agentic verification improvement.
}
\end{abstract}

\begin{IEEEkeywords}
formal verification, large language model, assertion generation
\end{IEEEkeywords}

\IEEEpeerreviewmaketitle

\section{Introduction}\label{sec:intro}

Hardware functional verification is critical in the VLSI design flow. It addresses the following question: whether an implementation adheres to its specification. 
The specifications are typically drafted in natural language by architects and then implemented with the RTL code by RTL designers. Verification engineers then check the functional correctness of the RTL designs according to the specifications.
In the verification process, assertion-based verification (ABV)~\cite{witharana2022survey} is a widely adopted technique, which utilizes assertions crafted from specifications to verify the functional behavior of RTL designs. ABV can be performed either by simulation or formal property verification (FPV), where assertions are often written in the form of SystemVerilog Assertions (SVAs). However, a significant challenge in ABV is the generation of sufficient, high-quality assertions. Currently, designing SVAs manually is a time-consuming and error-prone task, demanding unignorable human effort.

\begin{figure}[!t]
  \centering
  \includegraphics[width=1.0\linewidth]{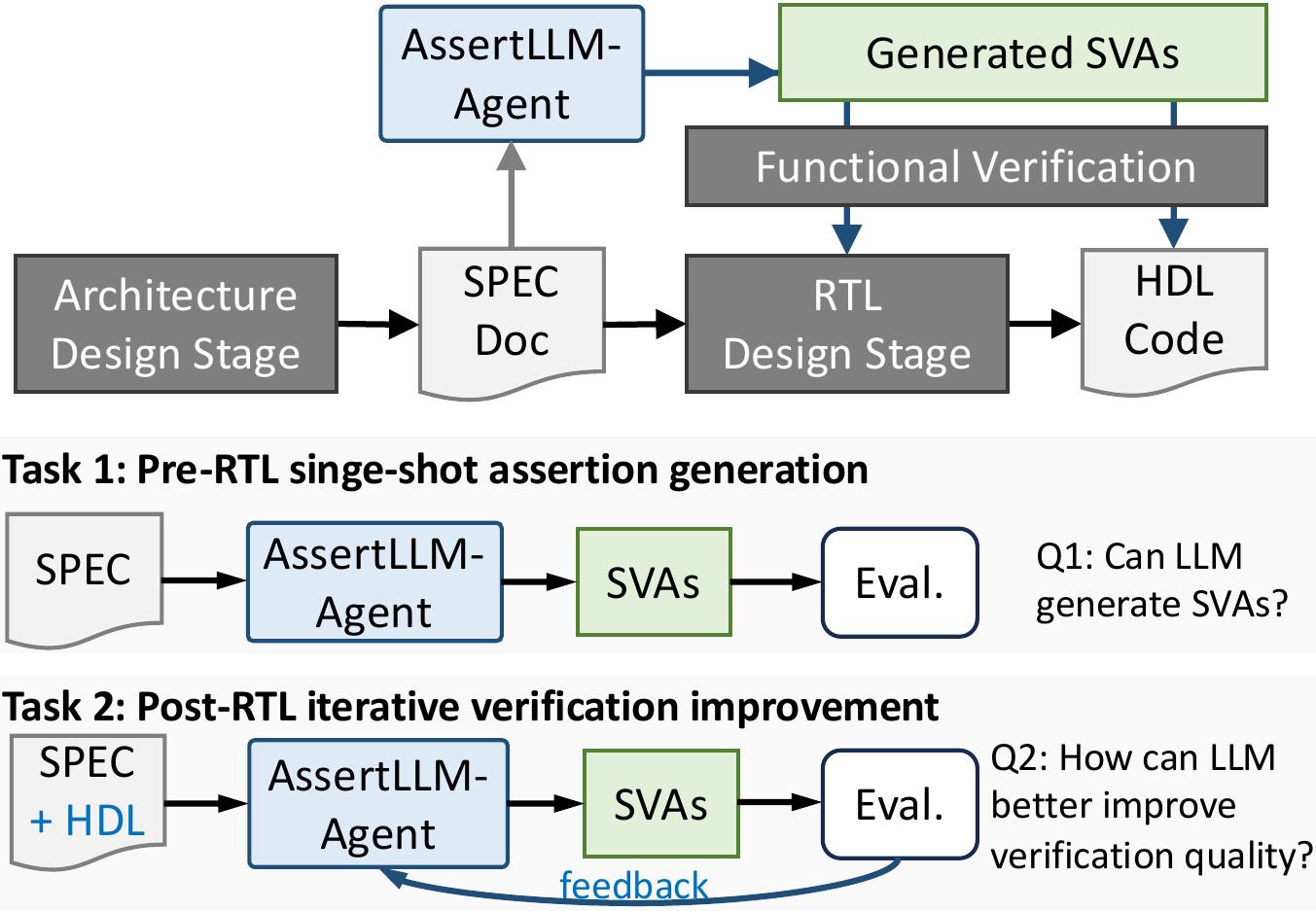}
      \caption{From single-shot SVA generation to iterative verification improvement. Phase I focuses on whether LLMs can generate assertions from specifications, while Phase II focuses on how LLM agents can improve verification quality through interaction with formal-verification feedback.}
  \label{fig:motivation}
  \vspace{-.2in}
\end{figure}

\textbf{LLM for verification Phase I: LLM-based assertion generation.}
Recent advances in large language models (LLMs) have significantly improved code generation and reasoning capabilities, leading to growing interest in applying LLMs to hardware verification. In formal verification, a series of recent studies~\cite{kande2024security,sun2023towards,liu2024domain, mali2024chiraag,yan2025assertllm,orenes2023using,wu2025spec2assertion,fu2026chatsva, shih2025flag, imperial2026specalign, gupta2025sangam, bai2025assertionforge,lyu2025assertgen,wang2025deepassert,lyu2026assertminer, ankireddy2025lasso, maddala2024laag,shahidzadeh2025automated,mashnoor2026language,wu2026qimeng, xu2024meic,zhou2025insights, ayalasomayajula2024lasp} have explored LLM-based generation of SVAs from natural-language specifications, RTL implementations, and waveform descriptions. Early efforts primarily focused on a fundamental question: \textbf{\emph{Can LLMs generate syntactically correct and semantically meaningful assertions?}}

Among these works, our AssertLLM~\cite{yan2025assertllm} was one of the earliest frameworks to systematically bridge natural-language hardware specifications and formal verification assertions through hierarchical decomposition and reasoning. Subsequent advances in frontier LLMs further improved assertion-generation quality through prompt engineering, supervised fine-tuning, retrieval augmentation, and larger-scale pretraining, making direct SVA generation increasingly feasible for many verification scenarios.

\new{
\textbf{LLM for verification Phase II: agentic verification quality improvement.}
Despite this progress, practical formal verification requires more than one-time assertion synthesis. In industrial workflows, engineers iteratively refine the verification testplan and assertion suite based on proof results, counterexamples, vacuity analysis, coverage reports, and bug-detection feedback. Therefore, the key challenge is shifting from generating assertions to improving verification quality. This motivates the central research question of Phase II: \textbf{\emph{How can LLM agents improve verification quality?}}
}

\new{
This distinction is critical because assertions that are syntactically correct or even formally proven may still be ineffective. They can be vacuous, weakly constraining, coverage-insufficient, or unable to detect realistic RTL bugs. Existing single-shot approaches primarily optimize \emph{generation quality} rather than \emph{verification quality}, leaving a gap between LLM-based assertion generation and practical verification closure. Although some recent works~\cite{tian2025assertcoder,kumar2025saarthi,gadde2025hey,viswambharan2026knowledge} have begun exploring agentic verification workflows, their feedback is often limited to a subset of verification metrics, such as proof success or coverage. In contrast, practical verification quality is inherently multi-dimensional and requires jointly considering proof results, coverage, and bug-detection capability.
}

\begin{table}[t]
\centering
\caption{\new{Existing works on automatically generating SVAs from natural language specifications.}}
\label{tab:related-work-comparison}
\scriptsize
\setlength{\tabcolsep}{1.0pt}
\renewcommand{\arraystretch}{1.12}

\resizebox{\columnwidth}{!}{\arrayrulecolor{black}
\begin{tabular}{@{}c >{\hspace{-1.1em}}c c c c c c c@{}}
\toprule
\multirow{3}{*}{\textbf{Category}}
& \multirow{3}{*}{\shortstack[c]{\textbf{Works}}}
& \multirow{3}{*}{\shortstack[c]{\textbf{SPEC}\\\textbf{format}}}
& \multicolumn{2}{c}{\textbf{Task}}
& \multicolumn{3}{c}{\textbf{Method}} \\
\cmidrule(lr){4-5}
\cmidrule(lr){6-8}

&
&
& \textbf{\shortstack{Pre-\\RTL}}
& \textbf{\shortstack{Post-\\RTL}}
& \textbf{\shortstack{Planning\\(testplan)}}
& \textbf{\shortstack{Memory\\(skill)}}
& \textbf{\shortstack{Tool\\feedback}} \\
\midrule

\raisebox{-.5\height}{\shortstack[c]{NLP-based\\sentence-to-SVA}}
& \cite{harris2016glast,frederiksen2020automated,parthasarathy2021spectosva}
& \raisebox{-.5\height}{\shortstack[c]{Partial\\Sentences}}
& \cmark
&
& \multicolumn{3}{c}{\textbf{NLP-based}} \\

\midrule

\multirow{2}{*}{\shortstack[c]{LLM-based\\sentence-to-SVA}}
& \cite{kande2024security,sun2023towards,liu2024domain}
& \multirow{2}{*}{\shortstack[c]{Partial\\Sentences}}
&
& \cmark
&
&
\\

& \cite{mali2024chiraag, orenes2023using}
&
&
& \cmark
&
&
& \cmark \\

\midrule

\multirow{5}{*}{\raisebox{-.5\height}{\shortstack[c]{\textbf{Phase I:} \\LLM-based\\assertion \\generation}}}
& {\setlength{\fboxsep}{1.2pt}%
\colorbox[HTML]{C5D9F1}{\strut\textbf{AssertLLM~\cite{yan2025assertllm}}}}
& \shortstack[c]{Entire file}
& \cmark
&
&
&
&
\\


& \cite{wu2025spec2assertion,fu2026chatsva}
& \multirow{5}{*}{\raisebox{-.5\height}{\shortstack[c]{Entire file}}}
& \cmark
&
& \cmark
&
\\

& \cite{shih2025flag, imperial2026specalign, gupta2025sangam}
&
& \cmark
&
&
&
\\

& \cite{bai2025assertionforge,lyu2025assertgen,wang2025deepassert,lyu2026assertminer}
&
&
& \cmark
& \cmark
&
\\

& \cite{ankireddy2025lasso, maddala2024laag,shahidzadeh2025automated,mashnoor2026language}
&
&
& \cmark
& 
&
& \cmark
\\

& \cite{wu2026qimeng, xu2024meic,zhou2025insights,ayalasomayajula2024lasp}
&
&
& \cmark
&
&
\\

\midrule

\multirow{3}{*}[0.5ex]{\shortstack[c]{\textbf{Phase II:} \\Agentic verification \\quality improvement}}
& \makebox[9.5em][c]{\hspace*{-0.35em}\rule{0pt}{2.8ex}\cite{tian2025assertcoder,kumar2025saarthi}}

& \multirow{2}{*}{\shortstack[c]{Entire file}}
&
& \cmark
&
&
& \cmark 
\\

&\cite{gadde2025hey,viswambharan2026knowledge}
&
&
& \cmark
& \cmark
&
& \cmark 
\\


& {\setlength{\fboxsep}{1.2pt}%
\colorbox[HTML]{C5D9F1}{\strut\textbf{AssertLLM-Agent}}}
& \shortstack[c]{Entire file}
& \cmark
& \cmark
& \cmark
& \cmark
& \cmark \\

\bottomrule
\end{tabular}%
}
\vspace{-.15in}
\end{table}

\new{
\textbf{AssertLLM-Agent: a self-improving agentic formal verification framework.}
This observation reflects a broader paradigm shift in LLM-driven hardware verification. The primary challenge is no longer merely generating SVAs, but enabling AI methods to iteratively improve verification quality through interaction with formal verification tools and feedback. Practical verification closure therefore requires an agentic workflow capable of planning, evaluation, debugging, refinement, and learning.
}

\begin{figure}[!t]
  \centering
  \includegraphics[width=0.9\linewidth]{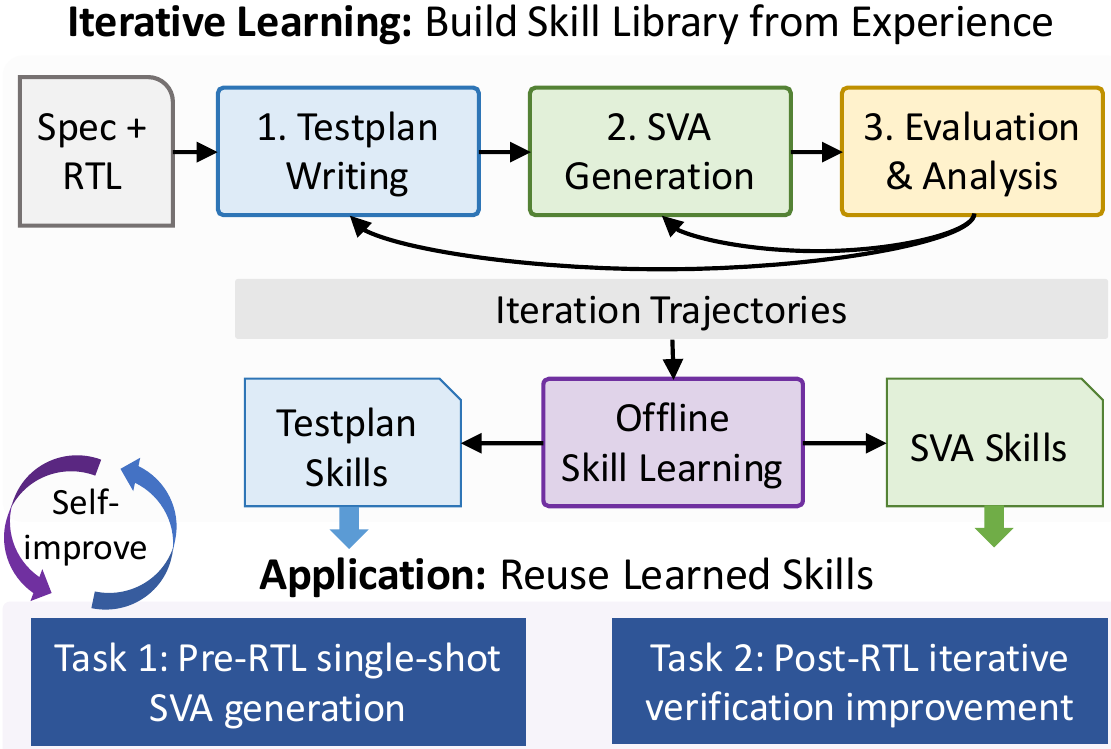}
      \caption{\new{Overview of AssertLLM-Agent. The framework combines an agentic verification workflow with offline skill learning: the workflow iteratively performs testplan writing, SVA generation, and evaluation analysis, while offline learning mines the verification trajectories into reusable testplan and SVA skills for self-improving.}}
  \label{fig:overview}
  \vspace{-.15in}
\end{figure}

\new{
To address this challenge, we propose \textbf{AssertLLM-Agent}, a self-improving agentic framework for formal property verification, as shown in~\Cref{fig:overview}. AssertLLM-Agent interacts with an industrial-standard formal verification environment to execute an agentic verification workflow and accumulate reusable verification skills for self-improvement. Specifically, \textbf{(1) Evaluation environment:} we adopt an industrial evaluation environment based on FPV results, coverage analysis, and mutation-based bug detection, providing measurable verification-quality feedback. \textbf{(2) Agentic verification workflow:} we introduce an iterative workflow that performs testplan writing, SVA generation, and evaluation analysis, using this feedback to refine the testplan and assertions toward verification improvement. \textbf{(3) Verification skill learning:} we convert the resulting verification trajectories into reusable testplan and SVA skills, enabling verification experience to accumulate and improve future verification tasks.
}

\new{
Together, these three components transform formal verification from a one-shot assertion-generation task into a continual verification-improvement process. AssertLLM-Agent not only generates assertions, but also evaluates, refines, and learns from verification feedback, enabling progressive improvement of verification quality across designs and iterations.
}

\new{
The main contributions of this work are summarized as follows:
}
\begin{itemize}
    \item \new{We propose AssertLLM-Agent, a self-improving agentic framework for formal property verification, advancing AI-driven hardware verification from single-shot assertion generation toward verification improvement.}
    \item \new{We develop an agentic verification workflow that iteratively performs testplan writing, SVA generation, and evaluation analysis, using formal-verification feedback to continuously improve assertion quality.}
    \item \new{We introduce a trajectory-based verification skill-learning framework that extracts reusable testplan and SVA skills from verification trajectories. The current skill library contains 38 testplan skills and 64 SVA skills, and can be continuously expanded as more cases are verified.}
    \item \new{We conduct extensive experiments on 20 RTL designs under a comprehensive industrial evaluation environment, including FPV, coverage analysis, and mutation-based bug detection, demonstrating the effectiveness, robustness, and scalability of AssertLLM-Agent.}

\end{itemize}

\section{Prelimiaries}


\subsection{Assertion-Based Formal Verification}
Assertion-based formal verification typically follows a structured workflow. (1) The \emph{inputs} include the design specification and RTL implementation: the specification defines the intended functionality, while the RTL provides the concrete signals and timing behavior to be checked. (2) Verification engineers develop a \emph{formal testplan} that organizes verification objectives, assumptions, and coverage targets. (3) These objectives are translated into \emph{SVAs}, which encode temporal and logical properties over RTL signals. (4) FPV engines \emph{evaluate} the RTL against the SVAs and report proof results, counterexamples, vacuity, coverage metrics, and other verification feedback.

This workflow is inherently iterative. Even when the RTL is functionally correct, an assertion suite may still be incomplete, vacuous, weak, or insufficient for bug detection. Therefore, practical verification closure requires repeatedly analyzing FPV feedback, coverage gaps, and mutation results, and then refining the testplan and SVAs accordingly. This motivates our formulation of assertion generation as an iterative verification improvement problem rather than a one-shot translation task.



\new{\subsection{LLM for SVA generation}}

\new{
Recent studies have explored LLMs for automating SVA generation, aiming to reduce the manual effort of translating design intent into formal properties~\cite{joel2024survey,fang2025survey,liu2026llm,qayyum2024llms,abdollahi2024hardware}. Early approaches primarily operated at the specification-sentence level, where assertions were generated from individual requirements, manually extracted design descriptions, or partial specifications. Traditional NLP methods translated natural-language requirements into assertions~\cite{harris2016glast,frederiksen2020automated,parthasarathy2021spectosva}, while later LLM-based methods generated or repaired assertions from similar localized contexts~\cite{kande2024security,sun2023towards,liu2024domain,mali2024chiraag,orenes2023using}.
}

\new{
AssertLLM~\cite{yan2025assertllm} extends this direction by reasoning over complete specification documents rather than isolated requirement sentences. Following this trend, recent works increasingly leverage full specifications and richer design contexts for SVA generation. These efforts can be broadly categorized into two phases:
}

\subsubsection{\new{Phase I: LLM-based Assertion Generation}}

\new{
The first phase focuses on whether LLMs can generate syntactically valid and functionally correct SVAs from design specifications. A representative pre-RTL setting uses the specification as the only input, requiring the model to derive assertions from complete specifications or specification-derived artifacts, such as structured requirements, protocol descriptions, testplans, or checkpoints~\cite{wu2025spec2assertion,fu2026chatsva,shih2025flag,imperial2026specalign,gupta2025sangam}. These approaches demonstrate the feasibility of LLM-based SVA generation, but specification-only inputs limit their ability to capture implementation-specific signals, timing, and hierarchy. 
}

\new{
Other methods enrich the prompt with RTL-derived or structurally extracted information~\cite{bai2025assertionforge,lyu2025assertgen,wang2025deepassert,lyu2026assertminer,wu2026qimeng,xu2024meic,zhou2025insights,ayalasomayajula2024lasp}, helping the model align properties with concrete implementation context. Some further use syntax logs, compilation feedback, simulation failures, or formal-verification reports to repair invalid or incorrect assertions~\cite{ankireddy2025lasso,maddala2024laag,shahidzadeh2025automated,mashnoor2026language}. However, these iterations mainly repair individual assertions rather than optimize the verification value of the assertion suite. Moreover, when RTL is used as generation context without a trusted golden implementation, the model may mistake buggy implementation behavior for intended functionality.
}

\subsubsection{\new{Phase II: Agentic Verification Quality Improvement}}
\new{The second phase focuses on improving the verification value of the assertion suite through feedback-driven or agentic refinement. Recent works have used mutation-detection outcomes~\cite{tian2025assertcoder}, coverage reports~\cite{wang2026coverassert,kumar2025saarthi,gadde2025hey,viswambharan2026knowledge}, and formal-verification feedback~\cite{kumar2025saarthi,gadde2025hey,viswambharan2026knowledge} to repair assertions, improve bug-detection capability, or guide generation toward uncovered behaviors. These feedback signals are useful, but each captures only one aspect of assertion quality. Practical verification closure requires a more comprehensive process that jointly considers specification grounding, FPV correctness, vacuity, coverage completeness, and mutation-based bug-detection effectiveness. This motivates AssertLLM-Agent, which treats assertion generation as an iterative verification improvement problem rather than a one-shot or locally repaired generation task.
}

\section{Overview of AssertLLM-Agent}

\begin{figure*}[!t]
  \centering
  \includegraphics[width=1.0\linewidth]{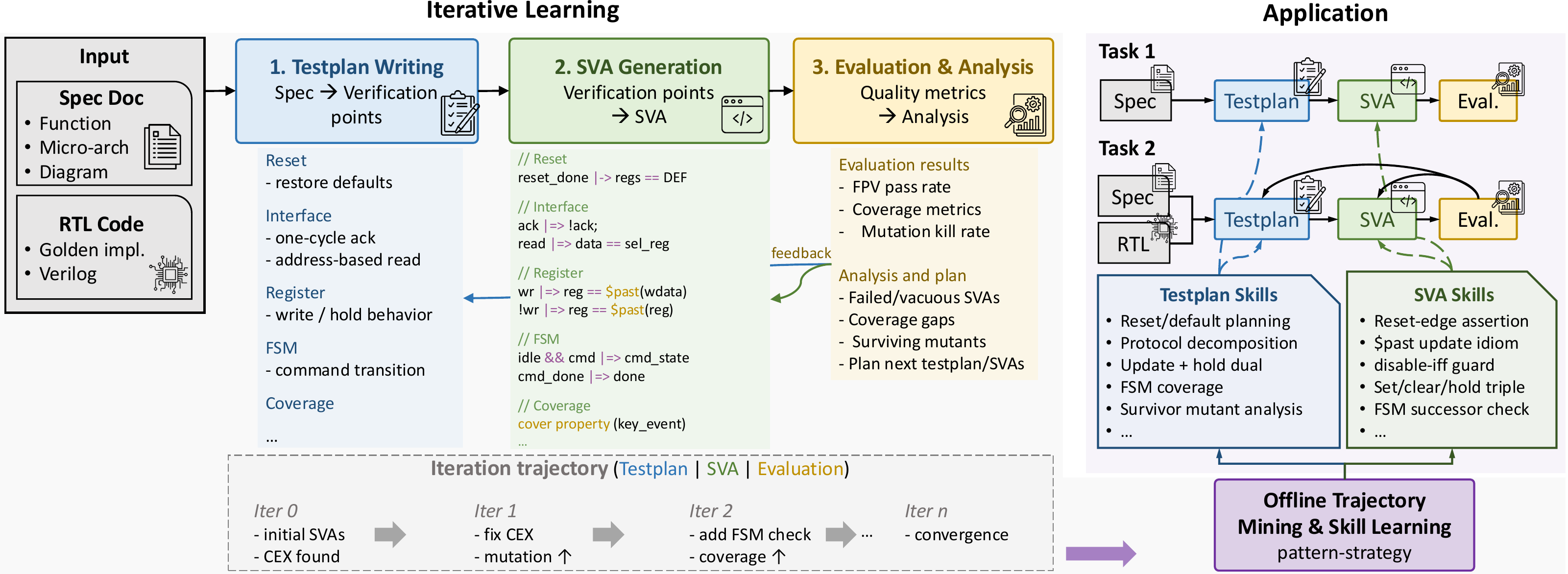}
      \caption{\new{Workflow of AssertLLM-Agent. The agentic verification workflow iteratively generates testplans and SVAs, evaluates them using formal verification and mutation analysis, and refines verification strategies through feedback. The resulting verification trajectories are mined by an offline skill-learning framework to construct reusable testplan and SVA skill libraries. The learned skills are reused for both pre-RTL single-shot assertion generation and post-RTL iterative verification improvement, enabling continual improvement across verification tasks.}}
  \label{fig:workflow}
\end{figure*}

Fig.~\ref{fig:workflow} presents the workflow of AssertLLM-Agent. The framework first defines two verification tasks and evaluates them with an industrial formal verification environment, as detailed in~\Cref{sec:task}. Task~1 measures whether LLMs can generate valid SVAs from specifications, while Task~2 measures whether LLM agents can improve verification quality through RTL context and formal-verification feedback. Verification quality is evaluated using FPV results, coverage metrics, and mutation-based bug-detection capability.

To address these tasks, AssertLLM-Agent combines an agentic verification workflow with offline skill learning. The workflow iteratively performs testplan writing, SVA generation, and evaluation analysis, using tool feedback to refine the assertion suite, as described in~\Cref{sec:workflow}. The resulting verification trajectories are then mined into reusable testplan and SVA skills, which are reused in future tasks to enable continual self-improvement across designs and iterations, as described in~\Cref{sec:skill}.

\section{Verification Tasks and Evaluation Environment}\label{sec:task}

\subsection{Verification Tasks}

We use two tasks to represent the two phases of LLM-based formal verification and to evaluate the progress from assertion generation to verification-quality improvement. Let $S$ denote the natural-language design specification, $R_{\mathrm{gold}}$ denote the golden RTL implementation, and $\mathcal{A}$ denote the generated assertion set. We use $\mathcal{F}(\cdot)$ to denote the LLM-based generation process, and $\mathcal{Q}(\cdot)$ to denote the evaluation function that returns verification-quality metrics $\mathcal{V}$.

\subsubsection{Task 1: Single-Shot Assertion Generation Capability}
This task represents Phase I, where the goal is to evaluate whether LLMs can generate valid and meaningful SVAs from specifications. The generator takes only the specification as input and produces an assertion set in a single generation pass:
\begin{equation}
\mathcal{A} = \mathcal{F}_{\mathrm{single}}(S).
\end{equation}

The generated assertions are then evaluated on the golden RTL implemented according to the specification $S$:
\begin{equation}
\mathcal{V} =
\mathcal{Q}(\mathcal{A}, R_{\mathrm{gold}}),
\end{equation}
This task measures the generation capability of LLMs under limited design context.

\subsubsection{\new{Task 2: Iterative Verification Quality Improvement}}

\new{This task represents Phase II, where the goal is to improve verification quality through RTL context\footnote{\new{This work assumes using a correct golden RTL code and focuses on assertion quality improvement. This setting reflects the common scenario where engineers develop and strengthen reusable assertions against a reference RTL before applying them during later RTL modifications or regressions. Bug hunting and bug fixing on buggy RTL are beyond the scope of this work.}} and formal verification feedback. At iteration $t$, the agent refines the assertion set as
\begin{equation}
\mathcal{A}^{(t+1)} = \mathcal{F}_{\mathrm{iter}}
\left(
S,
R_{\mathrm{gold}},
\mathcal{A}^{(t)},
\mathcal{V}^{(t)}
\right),
\end{equation}
where $\mathcal{V}^{(t)}
=
\mathcal{Q}(\mathcal{A}^{(t)},R_{\mathrm{gold}})$
denotes the verification feedback of this iteration.
}

\new{
The objective is to maximize verification quality while ensuring that the final assertion suite remains valid on the golden RTL:
\begin{equation}
\begin{aligned}
\max_{\mathcal{A}^{(T)}} \quad
& \mathcal{Q}(\mathcal{A}^{(T)},R_{\mathrm{gold}}) \\
\mathrm{s.t.} \quad
& \mathrm{Pass}(\mathcal{A}^{(T)},R_{\mathrm{gold}})=1 .
\end{aligned}
\end{equation}
The pass constraint ensures that the final assertions are both syntactically valid and functionally correct.
}
\subsection{Evaluation Environment}

We adopt an industrial-standard evaluation environment from the benchmark~\cite{wu2026assertllm2} for the two verification tasks . For Task~1, the environment evaluates the assertion suite generated from the specification in a single pass. For Task~2, the environment additionally provides feedback at each iteration, allowing the agent to refine the assertion suite and track verification-quality improvement over time.

\subsubsection{Input Designs}
Each evaluated case contains a natural-language specification $S$ and a reference RTL implementation $R_{\mathrm{gold}}$. The two tasks use these inputs differently. In Task~1, only $S$ is provided to the LLM during assertion generation, while $R_{\mathrm{gold}}$ is withheld and used only for FPV, coverage, and mutation-based evaluation. In Task~2, both $S$ and $R_{\mathrm{gold}}$ are provided to the agent, and $R_{\mathrm{gold}}$ is also used by the evaluation environment to generate feedback for iterative refinement.

\subsubsection{Industrial Formal Verification Engine}
Generated assertions are evaluated using the JasperGold FPV engine. For each assertion suite, the engine analyzes the RTL against the generated SVAs and produces proof results, counterexamples, vacuity information, and coverage reports. In Task~1, these reports serve as evaluation outputs. In Task~2, they are further used as feedback for subsequent refinement iterations.

\subsubsection{Evaluation Metrics}
We evaluate verification quality using four complementary metrics:
\begin{itemize}
    \item \textbf{FPV Pass Rate}: percentage of assertions proven on the golden RTL.
    \item \new{\textbf{FPV Coverage}: coverage reported by the FPV engine, including formal, COI, and proof coverage.}
    \item \new{\textbf{Mutation Kill Rate}: percentage of injected RTL mutations detected by the generated assertion suite.}
    \item \new{\textbf{Iterative Trajectory}: evolution of pass rate, coverage, and mutation kill rate across refinement iterations.}
\end{itemize}
Together, these metrics evaluate assertion correctness, verification completeness, bug-detection capability, and iterative convergence behavior.

\section{Agentic Verification Workflow}\label{sec:workflow}
AssertLLM-Agent proposes a staged agentic workflow for assertion generation and verification-quality improvement. Given the available design context, the agent performs three stages: \emph{testplan writing}, \emph{SVA generation}, and \emph{evaluation and analysis}. The first stage decomposes the specification and RTL context into interpretable verification objectives. The second stage translates these objectives into executable SVAs and cover properties. The third stage evaluates the generated assertions using formal verification and mutation analysis, producing proof, coverage, and bug-detection feedback.

For Task~1, this workflow is executed once to evaluate the assertion-generation capability of the LLM. For Task~2, the evaluation feedback is further used to refine the testplan and assertions in subsequent iterations. In this way, the same workflow supports both single-pass assertion generation and feedback-driven verification-quality improvement.

\begin{figure}[!h]
  \centering
  \includegraphics[width=0.9\linewidth]{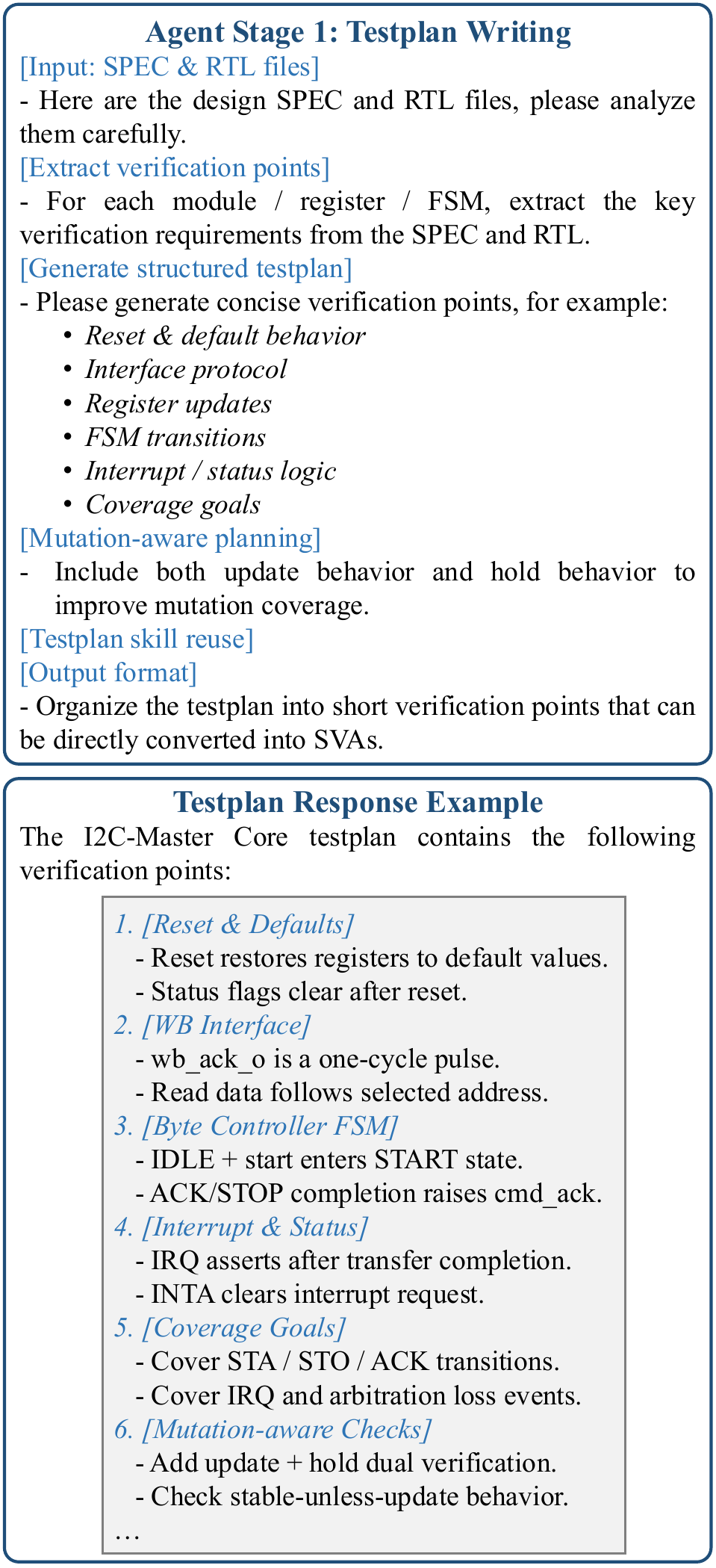}
  \caption{\new{Agent Stage 1: Testplan writing. The agent decomposes the specification into structured, interpretable verification points that capture functional behavior, coverage goals, and mutation-aware checks, bridging design intent and SVA generation.}}
  \label{fig:stage1}
\end{figure}

\new{
\subsection{Stage 1: Testplan Writing}
The first stage performs \emph{verification decomposition}. Instead of directly generating assertions from specifications, AssertLLM-Agent first identifies the verification objectives that should be covered by the assertion suite. This step follows industrial verification practice, where engineers typically construct a verification testplan before writing assertions. The testplan serves as an intermediate representation that bridges high-level design intent and executable formal properties, while providing an interpretable description of the verification reasoning process. A detailed example of this stage and its output is shown in~\Cref{fig:stage1}.
}

\new{
The agent jointly analyzes the specification and RTL implementation (if provided) to identify verification targets at multiple abstraction levels. At the functional level, it decomposes the design into behaviors such as reset logic, protocol transactions, register operations, FSM transitions, interrupt handling, and end-to-end functionality. At the verification level, it further expands these behaviors into verification obligations, including update and hold conditions, trigger and non-trigger scenarios, corner cases, and coverage goals.
}

\new{
The resulting testplan consists of structured verification points that explicitly describe \emph{what should be verified} before deciding \emph{how it should be verified}. Compared with direct SVA generation, this intermediate representation improves interpretability, enables systematic verification planning and refinement, and provides a reusable abstraction for subsequent assertion generation and skill learning.
}

\subsection{Stage 2: SVA Generation}

The second stage converts the structured testplan into executable SVAs and cover properties. Given each verification point, AssertLLM-Agent identifies the corresponding RTL signals, clocking events, reset conditions, and timing relationships, and then writes the formal property that checks the expected behavior.

A single verification point may lead to multiple properties. For example, a register-update objective may require both an update assertion and a hold assertion, while an FSM objective may require transition checks, legal-state constraints, and state-dependent output properties. Sequential behaviors are expressed using clocked temporal assertions, combinational behaviors are written as direct logical checks, and reset-sensitive behaviors are guarded to avoid invalid checks during reset cycles. Cover properties are also generated for important states, transitions, and rare events.

The output of this stage is an assertion file organized inside checker modules. Each property is self-contained, compatible with the available checker signals, and suitable for downstream FPV evaluation. In this way, the testplan is transformed from an interpretable verification plan into machine-checkable formal properties.

\begin{figure}[t]
  \centering
  \includegraphics[width=0.9\linewidth]{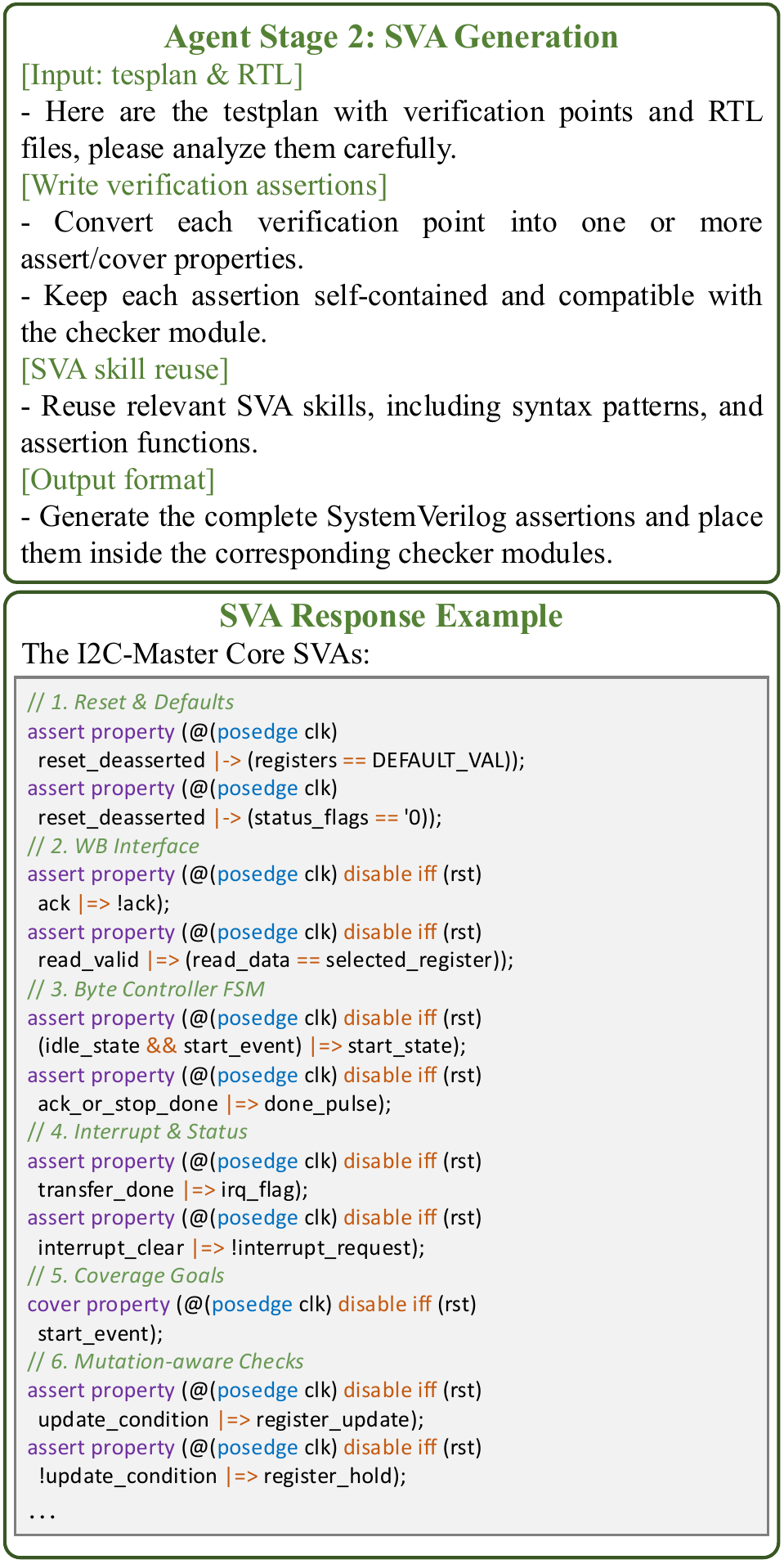}
  \caption{Agent Stage 2: SVA generation. The agent translates structured verification points into executable SVAs and cover properties, capturing functional correctness, temporal behavior, and reachability objectives for downstream formal verification.}
  \label{fig:stage2}
  \vspace{-.2in}
\end{figure}

\begin{figure}[!t]
  \centering
  \includegraphics[width=0.9\linewidth]{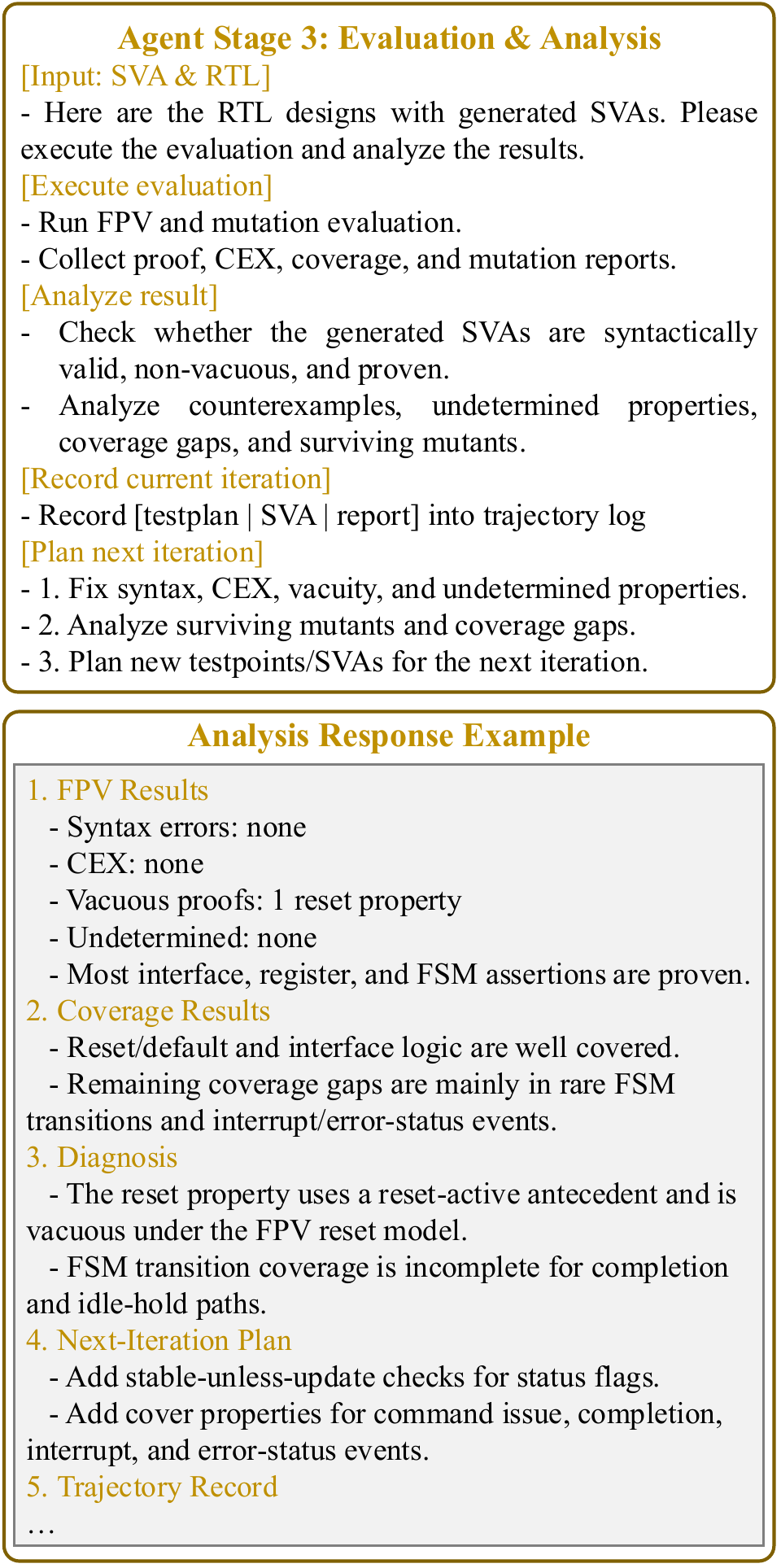}
  \caption{Agent Stage 3: Evaluation and analysis. FPV and mutation feedback are analyzed to distinguish incorrect, vacuous, weak, and coverage-insufficient assertions, turning tool reports into concrete refinement plans for the next iteration.}
  \label{fig:stage3}
\end{figure}

\subsection{Stage 3: Evaluation and Analysis}

The third stage evaluates the generated assertion suite and diagnoses verification gaps. Given the RTL implementation and generated SVAs, AssertLLM-Agent executes FPV and mutation analysis. FPV reports whether each property is proven, violated, vacuous, or undetermined, while mutation analysis measures the bug-detection capability of the assertion suite through mutation kill rate. In addition, formal, COI, and proof coverage metrics are collected to quantify verification completeness. A detailed example of this stage is shown in~\Cref{fig:stage3}.

The agent analyzes these reports from three complementary perspectives. Proof results evaluate assertion correctness: since the RTL is assumed to be the golden implementation, counterexamples indicate incorrect assumptions, timing mismatches, or assertion-generation errors, while vacuous and undetermined results reveal weak antecedents, unreachable conditions, or proof-complexity issues. Coverage reports evaluate verification completeness by exposing unverified design behaviors. Mutation results evaluate bug-detection capability through the mutation kill rate, indicating how effectively the current assertion suite detects injected design bugs.

For Task~1, these results are used only as final evaluation. 
\new{
For Task~2, they are further used as feedback for iterative improvement. Based on the diagnosis, the agent generates a refinement plan for the next iteration, such as fixing incorrect or vacuous assertions, strengthening weak properties, adding cover properties for uncovered states and transitions, introducing update-and-hold checks, and generating additional assertions when the mutation kill rate indicates insufficient bug-detection capability. Through this feedback-driven loop, AssertLLM-Agent progressively improves assertion correctness, verification completeness, and bug-detection capability toward verification improvement.
}

\new{
\section{Verification Skill Learning}\label{sec:skill}
While the agentic verification workflow enables verification-quality improvement for a single design, the resulting verification experience remains design-specific unless it can be generalized and reused. To address this limitation, AssertLLM-Agent introduces an offline skill-learning framework that mines verification trajectories and extracts reusable verification knowledge. The learned knowledge is organized into structured skill libraries and reused in future verification tasks, enabling continual self-improvement across designs and iterations.
}

\new{
\subsection{Trajectory Collection}
During verification, AssertLLM-Agent records the complete reasoning and refinement process as trajectories. Each trajectory consists of three components:
\begin{equation}
\mathcal{T} = \{P, A, E\},
\end{equation}
where $P$ denotes the generated testplan, $A$ denotes the synthesized assertion suite, and $E$ denotes the corresponding evaluation records, including FPV results, coverage reports, mutation-analysis results, and refinement decisions.
}

\new{
Unlike conventional datasets that only preserve final assertions, trajectories capture the complete verification lifecycle, including successful verification strategies, failed attempts, counterexample analyses, coverage-driven refinements, and mutation-driven improvements. These trajectories provide rich information for discovering reusable verification knowledge.
}

\new{
\subsection{Skill Extraction}
Given a collection of verification trajectories, we employ an auxiliary agent to perform offline trajectory mining to identify recurring verification patterns and successful refinement strategies. The extracted knowledge is represented as \emph{pattern--strategy} pairs. A pattern describes a recurring verification scenario, while the corresponding strategy describes how the scenario should be handled.
}

\new{
For example, a register-update pattern may consistently lead to an update-and-hold verification strategy, while an FSM pattern may lead to state-transition and state-output verification strategies. Similarly, recurring mutation-survivor patterns may reveal effective refinement actions for improving verification completeness and bug-detection capability.
}

\new{
By abstracting verification experience into pattern--strategy pairs, the learned knowledge becomes transferable across different designs and verification tasks rather than being tied to a specific RTL implementation.
}

\new{
\subsection{Verification Skill Libraries}
The extracted knowledge is organized into two complementary skill libraries:
}

\new{
\textbf{Testplan skills} capture reusable strategies for decomposing a design into verification objectives. Representative examples include functional decomposition of FSMs and register maps, mutation-aware planning through update-and-hold verification, coverage-oriented planning for critical states and transitions, and survivor-driven refinement strategies.
}

\new{
\textbf{SVA skills} capture reusable assertion-construction patterns. Typical examples include reset-default assertions, update-and-hold dual checks, stable-unless-update properties, pulse verification, FSM transition properties, structural connectivity checks, and coverage templates.
}

\new{
Detailed examples of these skills will be provided in~\Cref{sec:skill}. Compared with directly memorizing design-specific assertions, these skills encode higher-level verification knowledge that can be instantiated across different RTL implementations.
}

\new{
\subsection{Skill Retrieval and Reuse}
During subsequent verification tasks, AssertLLM-Agent retrieves relevant skills according to the available design context and verification objectives. Retrieved testplan skills guide verification decomposition, while SVA skills assist assertion generation and refinement. Detailed experimental results on the effectiveness of the learned skills will be provided in~\Cref{sec:abl}.
}

\new{
For Task~1, where only the specification is available, the agent retrieves testplan skills to decompose design requirements into verification points and then applies SVA skills to generate assertions and cover properties. In this setting, the learned skills serve as reusable verification expertise that improves the completeness and quality of specification-driven assertion generation. 
}

\new{
For Task~2, where RTL context and verification feedback are available, the agent additionally leverages learned skills during iterative refinement. Testplan skills help identify missing verification objectives from coverage gaps and surviving mutants, while SVA skills provide reusable solutions for recurring verification patterns such as reset handling, register updates, FSM verification, and structural consistency checking. The retrieved skills therefore accelerate verification improvement by guiding both assertion generation and feedback-driven refinement.
}

\section{Experimental Results}

\subsection{Experimental Setup}

\new{
\textbf{Dataset.}
We evaluate AssertLLM-Agent on 20 RTL designs randomly sampled from the AssertLLM2 benchmark~\cite{wu2026assertllm2}. Each design is accompanied by a natural-language specification, a golden RTL implementation, and a formal verification environment. The selected designs cover diverse hardware functionalities and verification scenarios, including communication protocols, arithmetic units, cryptographic modules, controllers, and application-specific accelerators. As summarized in~\Cref{tab:data}, the specifications contain 207 lines and 2,596 tokens on average, while the RTL implementations contain 1,539 lines of code, spanning 7 Verilog files and 9 modules on average. The largest designs exceed 4,000 RTL lines and contain up to 30 modules, providing a diverse evaluation set for both assertion generation and verification improvement.
}

\new{
\textbf{Implementation of AssertLLM-Agent.}
AssertLLM-Agent is implemented on top of the Claude Code command-line interface (CLI). The framework itself is agent-platform agnostic and can be readily deployed on other agentic coding environments through the same markdown-based workflow specification. Unless otherwise stated, we use Claude Opus 4.7 as the primary backbone LLM model throughout the experiments. To study the impact of model capability, we additionally evaluate Claude Sonnet and Claude Haiku in the scaling experiments.
}

\new{
\textbf{Evaluation environment and metrics.}
We adopt the industrial evaluation environment from AssertLLM2~\cite{wu2026assertllm2}. Generated assertions are evaluated using the JasperGold FPV engine. For each assertion suite, the engine produces proof results, counterexamples, vacuity information, and coverage reports, while mutation analysis evaluates bug-detection capability through injected RTL mutants.
}

\new{
We evaluate our AssertLLM-Agent under the two verification tasks defined in~\Cref{sec:task}. Task~1 evaluates pre-RTL assertion generation, where assertions are generated directly from the specification without iterative feedback. Task~2 evaluates post-RTL verification improvement, where the agent refines the assertion suite using formal-verification feedback for up to 10 iterations.
}

\new{
For each design, we report the number of generated assertions (\#. SVA), FPV pass rate (Pass), COI coverage, proof coverage, formal coverage, and mutation kill rate. Pass measures the percentage of generated assertions that are syntactically valid and proven by JasperGold within the time limit. COI coverage quantifies the fraction of design logic structurally covered by the assertion suite. Proof coverage and formal coverage measure the extent to which design behavior is justified by completed formal analysis. Mutation kill rate measures the percentage of injected RTL mutants detected by the generated assertions. For Task~2, the same environment additionally provides iterative feedback to support verification-quality improvement. Unless otherwise specified, all reported results are averaged across the evaluated designs.
}

\begin{table}[!t]

\caption{\new{Statistics of the evaluated specification documents and RTL designs.}}
\resizebox{0.5\textwidth}{!}{\arrayrulecolor{black}

\begin{tabular}{c||cc|ccc} \toprule
\multirow{2}{*}{\textbf{Design}} & \multicolumn{2}{c|}{\textbf{Spec}} & \multicolumn{3}{c}{\textbf{RTL}}         \\  \cmidrule{2-6}
                                 & \#. Lines       & \#. Tokens      & LoC           & \#. Files  & \#. Modules \\ \midrule \midrule
graph\_accel                     & 288             & 4239            & 4830          & 19         & 19          \\
tiny\_pairing                    & 162             & 2024            & 1313          & 8          & 17          \\
gaussian                         & 166             & 1924            & 1064          & 7          & 7           \\
fpu                              & 146             & 1965            & 1359          & 8          & 8           \\
counter                          & 145             & 1941            & 272           & 3          & 1           \\
ethernet                         & 140             & 2102            & 251           & 1          & 1           \\
i2c                              & 282             & 4781            & 1281          & 5          & 3           \\
i2c\_control                     & 257             & 3108            & 1281          & 5          & 3           \\
i2c\_slave                       & 190             & 2207            & 843           & 6          & 4           \\
rtfsimpleuart                    & 113             & 868             & 863           & 4          & 4           \\
sd\_mmc                          & 350             & 4423            & 3500          & 16         & 14          \\
spi                              & 217             & 2465            & 458           & 3          & 2           \\
uart                             & 196             & 2265            & 332           & 4          & 4           \\
sd\_card                         & 364             & 4530            & 3243          & 16         & 18          \\
xgate                            & 332             & 4338            & 4177          & 7          & 17          \\
aes\_core                        & 200             & 2151            & 1247          & 8          & 19          \\
ecg                              & 199             & 2274            & 1635          & 5          & 30          \\
ima\_decoder                     & 149             & 1539            & 292           & 1          & 1           \\
ima\_encoder                     & 132             & 1477            & 387           & 1          & 1           \\
pid\_controller                  & 113             & 1290            & 2151          & 5          & 12          \\ \midrule
\textbf{Avg.}                    & \textbf{207}    & \textbf{2596}   & \textbf{1539} & \textbf{7} & \textbf{9}  \\ \bottomrule
\end{tabular}

}

\label{tab:data}
\end{table}

\begin{table*}[!h]

\caption{\new{Evaluation on 20 designs. Task~1 evaluates pre-RTL single-shot SVA generation, while Task~2 evaluates post-RTL iterative verification quality improvement.}}
\resizebox{\textwidth}{!}{\arrayrulecolor{black}

\begin{tabular}{cc||cc|ccc|c||cc|ccc|c} \toprule
\multirow{3}{*}{Case} & \multirow{3}{*}{Design} & \multicolumn{6}{c||}{\textbf{Task 1: Pre-RTL single-shot SVA generation}}                                                    & \multicolumn{6}{c}{\textbf{Task 2: Post-RTL iterative verification improvement}}                                                 \\ \cmidrule{3-14}
                      &                         & \multirow{2}{*}{\#. SVA} & \multirow{2}{*}{Pass} & \multicolumn{3}{c|}{Coverage}                  & \multirow{2}{*}{{\begin{tabular}[c]{@{}c@{}}Mutation   \\      Kill Rate\end{tabular}}} & \multirow{2}{*}{\#. SVA} & \multirow{2}{*}{Pass}   & \multicolumn{3}{c|}{Coverage}                  & \multirow{2}{*}{{\begin{tabular}[c]{@{}c@{}}Mutation   \\      Kill Rate\end{tabular}}} \\ \cmidrule{5-7} \cmidrule{11-13}
                      &                         &                          &                       & COI           & Proof         & Formal        &                           &                          &                         & COI           & Proof         & Formal        &                           \\ \midrule \midrule
1                     & graph\_accel            & 93                       & 94\%                  & 71\%          & 18\%          & 18\%          & 0\%                       & 188                      & \multirow{20}{*}{100\%} & 72\%          & 44\%          & 44\%          & 100\%                     \\
2                     & tiny\_pairing           & 39                       & 79\%                  & 93\%          & 76\%          & 73\%          & 0\%                       & 182                      &                         & 98\%          & 32\%          & 28\%          & 100\%                     \\
3                     & gaussian                & 25                       & 76\%                  & 83\%          & 50\%          & 48\%          & 100\%                     & 116                      &                         & 91\%          & 86\%          & 56\%          & 100\%                     \\
4                     & fpu                     & 42                       & 95\%                  & 96\%          & 95\%          & 95\%          & 0\%                       & 113                      &                         & 98\%          & 97\%          & 97\%          & 100\%                     \\
5                     & counter                 & 27                       & 100\%                 & 100\%         & 82\%          & 82\%          & 95\%                      & 59                       &                         & 98\%          & 85\%          & 88\%          & 95\%                      \\
6                     & ethernet                & 45                       & 97\%                  & 97\%          & 87\%          & 87\%          & 100\%                     & 132                      &                         & 100\%         & 90\%          & 90\%          & 100\%                     \\
7                     & i2c                     & 64                       & 90\%                  & 93\%          & 37\%          & 37\%          & 100\%                     & 181                      &                         & 99\%          & 87\%          & 87\%          & 100\%                     \\
8                     & i2c\_control            & 76                       & 72\%                  & 86\%          & 53\%          & 53\%          & 0\%                       & 176                      &                         & 99\%          & 88\%          & 88\%          & 100\%                     \\
9                     & i2c\_slave              & 59                       & 83\%                  & 96\%          & 67\%          & 67\%          & 0\%                       & 124                      &                         & 90\%          & 68\%          & 73\%          & 94\%                      \\
10                    & rtfsimpleuart           & 46                       & 78\%                  & 89\%          & 50\%          & 48\%          & 0\%                       & 135                      &                         & 99\%          & 74\%          & 69\%          & 75\%                      \\
11                    & sd\_mmc                 & 51                       & 74\%                  & 64\%          & 29\%          & 26\%          & 0\%                       & 114                      &                         & 81\%          & 62\%          & 50\%          & 70\%                      \\
12                    & spi                     & 53                       & 96\%                  & 97\%          & 73\%          & 73\%          & 0\%                       & 217                      &                         & 100\%         & 92\%          & 92\%          & 100\%                     \\
13                    & uart                    & 44                       & 97\%                  & 89\%          & 79\%          & 79\%          & 0\%                       & 111                      &                         & 100\%         & 89\%          & 89\%          & 100\%                     \\
14                    & sd\_card                & 69                       & 95\%                  & 83\%          & 22\%          & 16\%          & 0\%                       & 137                      &                         & 92\%          & 61\%          & 41\%          & 63\%                      \\
15                    & xgate                   & 53                       & 54\%                  & 69\%          & 53\%          & 53\%          & 100\%                     & 166                      &                         & 95\%          & 60\%          & 60\%          & 89\%                      \\
16                    & aes\_core               & 35                       & 82\%                  & 99\%          & 85\%          & 85\%          & 0\%                       & 166                      &                         & 100\%         & 92\%          & 92\%          & 100\%                     \\
17                    & ecg                     & 49                       & 91\%                  & 97\%          & 32\%          & 22\%          & 0\%                       & 135                      &                         & 98\%          & 32\%          & 22\%          & 90\%                      \\
18                    & ima\_decoder            & 20                       & 80\%                  & 81\%          & 39\%          & 39\%          & 0\%                       & 91                       &                         & 100\%         & 97\%          & 97\%          & 90\%                      \\
19                    & ima\_encoder            & 29                       & 79\%                  & 80\%          & 40\%          & 40\%          & 0\%                       & 147                      &                         & 100\%         & 96\%          & 96\%          & 100\%                     \\
20                    & pid\_controller         & 52                       & 73\%                  & 96\%          & 35\%          & 35\%          & 0\%                       & 111                      &                         & 99\%          & 95\%          & 95\%          & 79\%                      \\ \midrule \rowcolor[HTML]{C5D9F1}
                      & \textbf{Avg.}           & \textbf{49}              & \textbf{84\%}         & \textbf{88\%} & \textbf{55\%} & \textbf{54\%} & \textbf{25\%}             & \textbf{140}             & \textbf{100\%}          & \textbf{95\%} & \textbf{76\%} & \textbf{73\%} & \textbf{92\%}         \\ \bottomrule    
\end{tabular}

}

\begin{tablenotes}\footnotesize
\item ``Pass'' denotes the percentage of generated SVAs that pass syntax checking and FPV in JasperGold within the time limit.
\item Coverage columns report COI coverage, proof coverage, and formal coverage. Mutation kill rate is computed over the injected RTL mutants for each design.
\end{tablenotes} 

\label{tbl:eval}
\end{table*}

\new{
\subsection{Results on Assertion Generation and Verification Quality Improvement}
We evaluate our AssertLLM-Agent under the two proposed representative tasks, as shown in \Cref{tbl:eval}. Task~1 reflects the first phase of LLM for verification, where the goal is to assess whether LLMs can generate valid SVAs from specifications. Task~2 reflects the second phase, where the goal is to assess whether an LLM agent can improve verification quality using RTL context and formal-tool feedback. The two tasks serve as complementary evaluations of the progression from assertion-generation capability to verification-quality improvement.
}

\new{
In Task~1, AssertLLM-Agent generates 49 SVAs per design on average with an 84\% pass rate. Since the agent only observes the natural-language specification and does not access the RTL during generation, this setting evaluates the basic capability of LLMs to translate specifications into formal properties. The generated assertions achieve 88\% COI coverage on average when evaluated against the reference RTL, showing that specification-only generation can still produce assertions connected to substantial RTL logic. However, proof coverage, formal coverage, and mutation kill rate remain 55\%, 54\%, and 25\%, respectively. These results indicate that specification-only SVA generation can produce meaningful assertions, but lacks the implementation timing, signal-level details, and feedback needed to systematically strengthen verification quality.
}

\new{
In Task~2, AssertLLM-Agent operates in a different setting where both RTL context and formal-verification feedback are available. Under this verification-quality-improvement setting, the agent generates 140 SVAs per design on average and achieves a 100\% pass rate. The resulting assertion suites achieve 95\% COI coverage, 76\% proof coverage, 73\% formal coverage, and 92\% mutation kill rate on average. These results show that, when RTL context and tool feedback are available, LLM agents can move beyond assertion generation and construct stronger assertion suites that improve verification completeness and bug-detection capability. We also visualize the verification quality improvement trajectory in~\Cref{sec:traj}
}

\begin{figure*}[!h]
  \centering
  \includegraphics[width=1\linewidth]{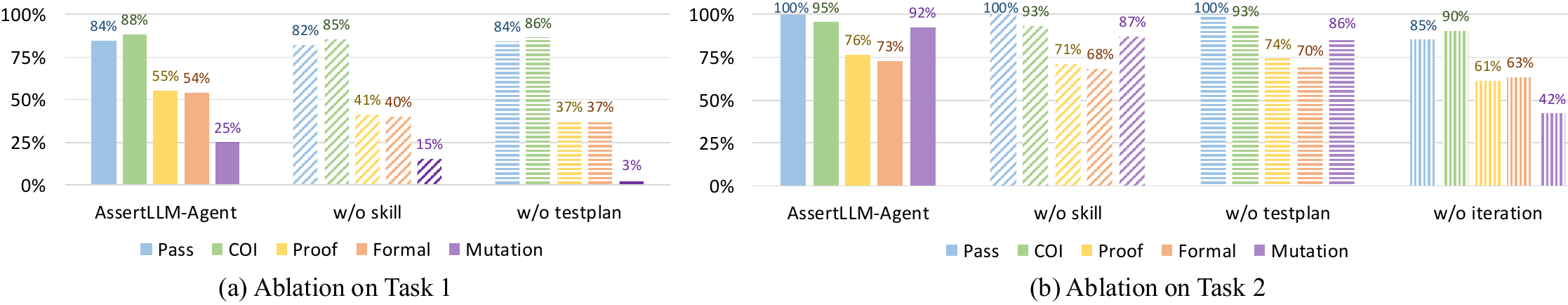}
  \caption{\new{Ablation study on the two verification tasks. We evaluate the impact of skill learning, testplan generation, and iterative refinement on verification quality metrics.}}
  \label{fig:ablation}
\end{figure*}

\new{
\subsection{Ablation Study}\label{sec:abl}
We conduct ablation studies on both verification tasks to understand the contribution of each component, as shown in~\Cref{fig:ablation}. We evaluate three key components of AssertLLM-Agent: (1) structured testplan decomposition, (2) learned verification skills, and (3) iterative refinement with formal-verification feedback.
}

\new{
For Task~1, removing the skill library reduces mutation kill rate from 25\% to 15\%, while removing the testplan further reduces it to 3\%. Similar trends are observed for proof and formal coverage. These results indicate that both reusable verification knowledge and structured verification decomposition are important for specification-driven assertion generation, with the testplan contributing the largest improvement.
}

\new{
For Task~2, all three components contribute to verification quality. Removing the skill library or testplan causes moderate degradation across coverage and mutation metrics, demonstrating the value of reusable verification knowledge and structured planning. In contrast, removing iterative refinement leads to the largest performance drop, reducing mutation kill rate from 92\% to 42\% and proof/formal coverage from 76\%/73\% to 61\%/63\%. This result shows that closed-loop interaction with formal-verification tools is the primary driver of verification improvement, while the testplan and skill library improve how effectively the agent utilizes verification feedback.
}

\begin{figure*}[!h]
  \centering
  \includegraphics[width=1\linewidth]{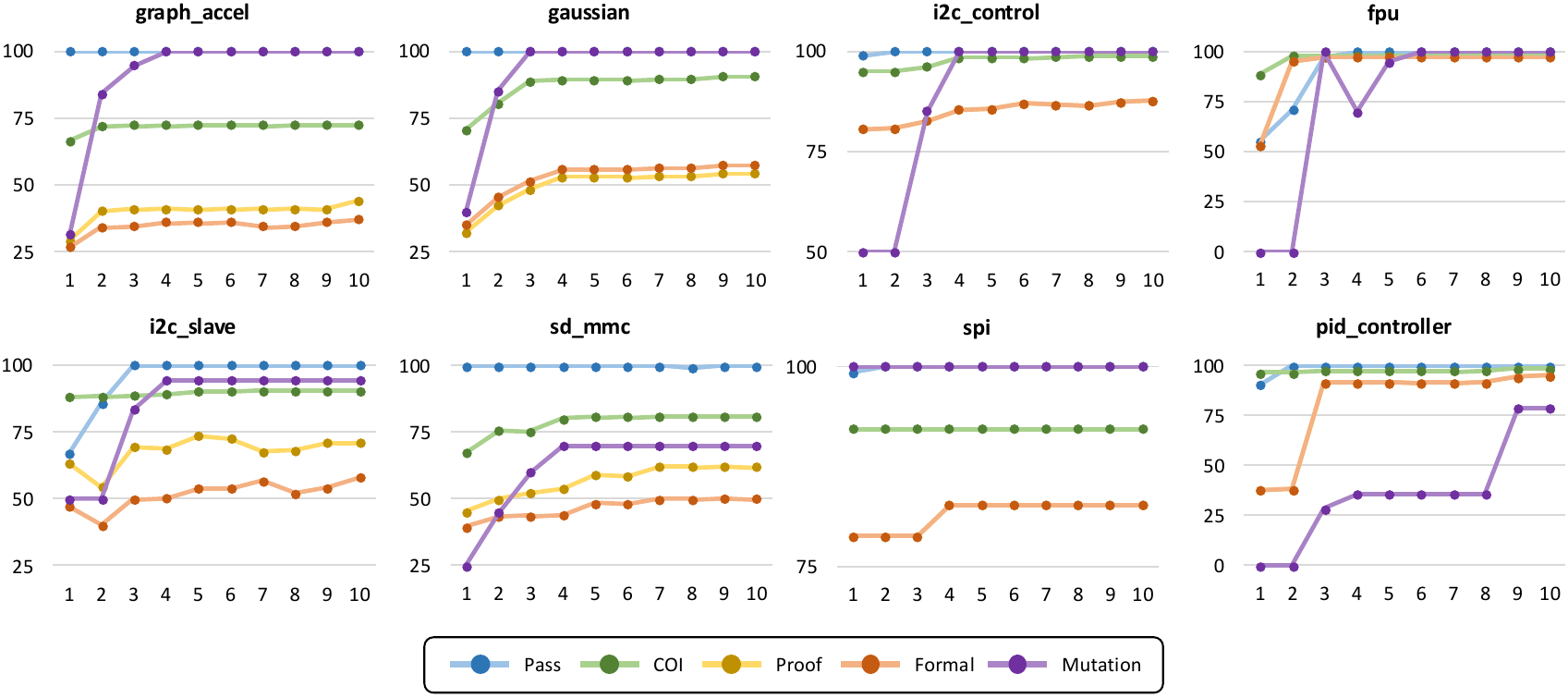}
  \caption{\new{Verification quality improving trajectories on 8 designs. Each curve shows how the assertion pass rate, COI coverage, proof coverage, formal coverage, and mutation kill rate evolve across 10 iterative refinement rounds.}}
  \label{fig:trajectory}
\end{figure*}

\new{
\subsection{Visualization of Verification Quality Improvement}\label{sec:traj}
\Cref{fig:trajectory} visualizes verification quality improvement trajectories for 8 designs across the 10 iterations. A consistent trend is that FPV pass rate reaches or stays near 100\% early, while coverage and mutation metrics improve more gradually. This shows that obtaining valid and proven assertions is only the first step: an assertion suite can pass FPV but still fail to cover important behaviors or detect injected bugs.
}

\new{
The trajectories further illustrate the value of iterative feedback. Designs such as \texttt{graph\_accel}, \texttt{gaussian}, and \texttt{i2c\_control} require multiple rounds before mutation kill rate reaches 100\%, despite already having high pass rates. More difficult cases such as \texttt{sd\_mmc} and \texttt{pid\_controller} show slower improvement and metric plateaus, reflecting uncovered states, rare events, weak assertions, or surviving mutants. These trends demonstrate that verification improvement is a feedback-driven process: each iteration exposes different gaps and guides the agent to repair assertions, add coverage-oriented properties, or introduce mutation-targeted checks.
}

\begin{figure*}[!h]
  \centering
  \includegraphics[width=1\linewidth]{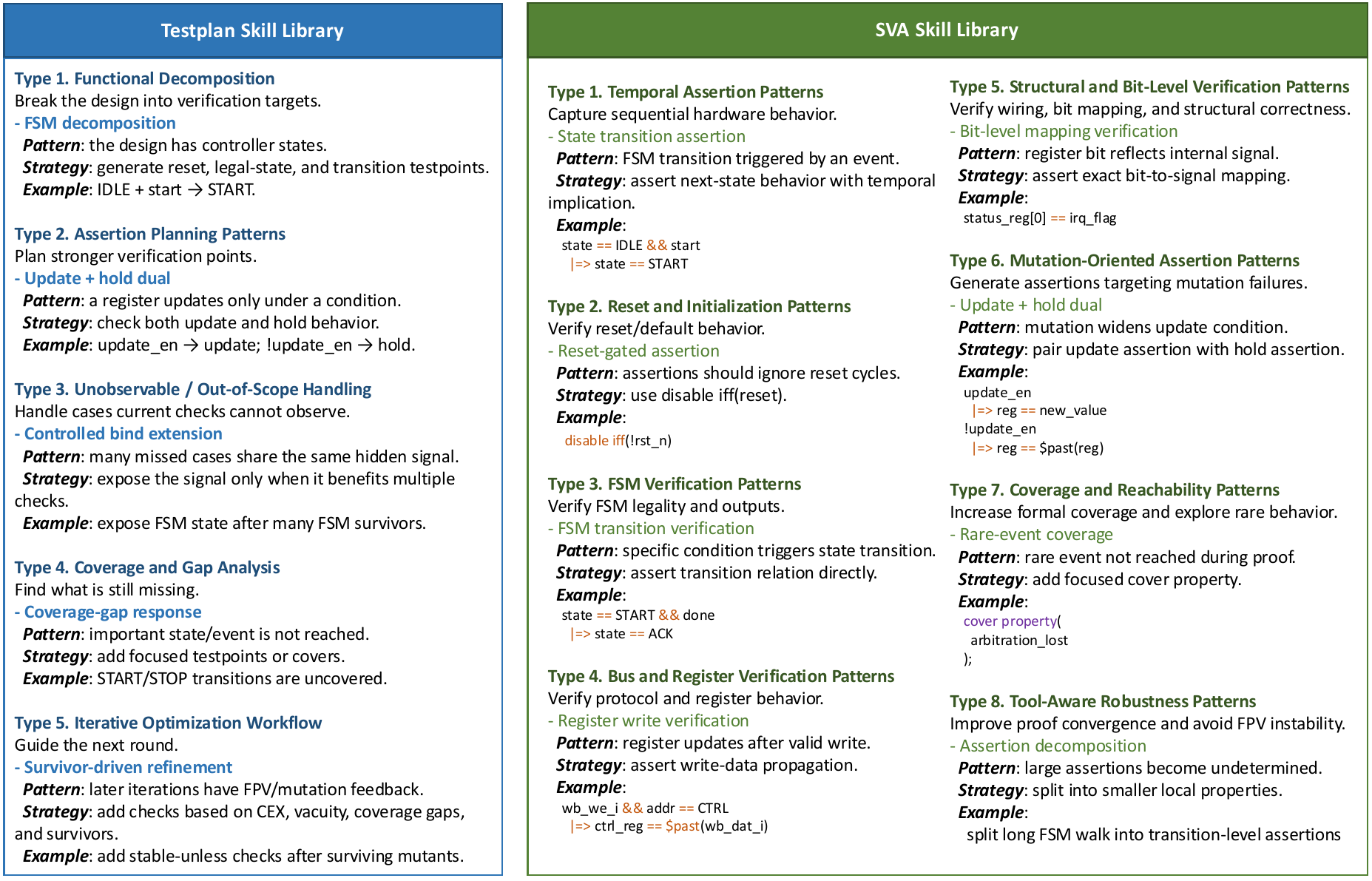}
    \caption{\new{Learned verification skill library. AssertLLM-Agent extracts reusable testplan skills for verification planning and SVA skills for assertion construction, enabling continual self-improvement across verification tasks.}}
  \label{fig:skill}
\end{figure*}

\new{
\subsection{Learned Skill Analysis}\label{sec:skill}
\Cref{fig:skill} summarizes the verification skills learned by AssertLLM-Agent. The goal is to distill successful verification trajectories into reusable knowledge, allowing future designs to benefit from prior verification experience. In practice, testplan skills guide \emph{what to verify}, while SVA skills guide \emph{how to verify}. Currently, AssertLLM-Agent accumulates 38 testplan skills and 64 SVA skills organized into two complementary libraries. As more verification trajectories are collected, both libraries can be continuously expanded, enabling long-term self-improvement without retraining the underlying LLM.
}

\new{
The testplan skill library captures high-level verification planning knowledge. As shown in \Cref{fig:skill}, the learned skills cover functional decomposition, assertion-planning patterns, handling of unobservable signals, coverage-gap analysis, and iteration-level refinement strategies. These skills help the agent identify verification objectives, prioritize uncovered behaviors, and plan effective refinement actions based on verification feedback.
}

\new{
The SVA skill library captures assertion-construction knowledge. The learned skills span temporal assertions, reset and initialization handling, FSM verification, bus and register checks, structural and bit-level verification, mutation-oriented assertions, coverage and reachability properties, and tool-aware robustness patterns. Each skill is represented as a pattern--strategy pair with a representative example, making the learned knowledge interpretable, reusable, and transferable across designs. Together, the two libraries provide reusable expertise covering the entire verification workflow, from verification planning to assertion construction and feedback-driven refinement.
}

\begin{figure}[!h]
  \centering
  \includegraphics[width=1\linewidth]{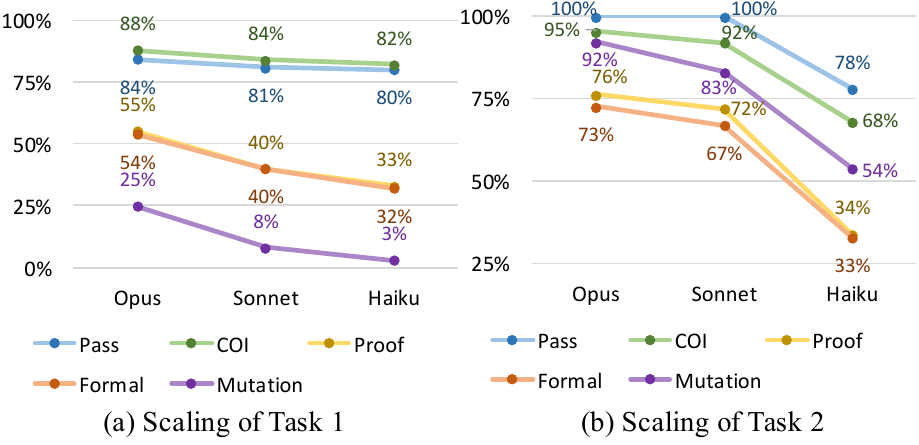}
  \caption{\new{Scaling analysis across LLM backbones for the two verification tasks. Stronger models improve assertion generation, while iterative tool feedback reduces the gap between Opus and Sonnet in verification improvement.}}
  \label{fig:scale}
\end{figure}

\new{
\subsection{Scaling of AssertLLM-Agent}
We further evaluate the impact of backbone model capability using Claude Opus, Sonnet, and Haiku, as shown in~\Cref{fig:scale}. For Task~1, stronger models consistently achieve better verification quality. Opus achieves the highest pass rate, coverage, and mutation kill rate, while Sonnet and Haiku exhibit progressively larger degradation in proof coverage, formal coverage, and mutation detection. The gap is particularly pronounced for mutation kill rate, indicating that specification-driven assertion generation relies heavily on the model's ability to infer strong verification properties from natural-language descriptions alone.
}

\new{
For Task~2, the same trend remains observable. Opus achieves the best overall verification quality, while Sonnet remains close across most metrics. In contrast, Haiku exhibits noticeable degradation in pass rate, coverage, and mutation kill rate. These results suggest that iterative verification improvement still depends on the underlying reasoning capability of the backbone model. Although formal-verification feedback helps identify verification gaps, the agent must still interpret the feedback, localize root causes, and synthesize effective refinements. Consequently, stronger reasoning models remain advantageous even in a feedback-driven verification workflow.
}

\section{Discussion}

\subsection{Specification as the Bottleneck}
The quality of generated assertions is fundamentally bounded by the quality of the input specification. While modern LLMs have demonstrated increasingly strong reasoning and code-generation capabilities, they cannot recover information that is absent from the specification itself. Existing hardware specifications are typically written as a shared artifact for both RTL implementation and verification; however, the information required by these two tasks is often different. RTL generation primarily focuses on intended functionality, whereas assertion generation additionally requires temporal constraints, environment assumptions, forbidden behaviors, corner cases, and coverage objectives. As a result, a specification that is sufficient for RTL development may still be incomplete for formal verification.

This observation suggests that specification quality may ultimately be more important than assertion-generation techniques themselves. Future research could therefore extend beyond stronger generation models toward verification-oriented specification methodologies, including ambiguity detection, missing-requirement identification, and automatic specification enrichment.

\subsection{\new{Single-Agent versus Multi-Agent for Agentic Verification}}
\new{
An important design choice for agentic verification is whether to adopt a single-agent or multi-agent architecture. We choose a single-agent design because testplan generation, SVA generation, and verification refinement all rely on the same design context, including the specification, RTL implementation, and verification feedback. Maintaining a unified context allows the agent to consistently reason about verification objectives, generated assertions, coverage gaps, and mutation results across iterations. While multi-agent systems may offer advantages in parallel exploration and context scalability, decomposing the workflow into separate agents can introduce duplicated context and fragmented reasoning. 
}

\new{
Future multi-agent verification systems may therefore benefit more from a divide-and-conquer strategy over verification targets (e.g., interfaces, FSMs, datapaths, and register maps) rather than workflow stages. This decomposition partitions the verification space into semantically meaningful subproblems while enabling scalable parallel exploration.
}

\new{
\subsection{Toward Deeper Semantic Verification via Neuro-Symbolic}
Most existing LLM-based assertion generation approaches, including our current framework, primarily generate assertions by translating observable RTL behaviors into temporal properties. Consequently, many generated assertions act as behavioral restatements of the RTL implementation and mainly verify local implementation semantics. While useful for detecting implementation errors, such assertions often fail to capture higher-level properties such as end-to-end correctness, protocol invariants, and architectural constraints.
}

\new{
We believe a promising future direction is the deep integration of LLMs and agents with symbolic formal methods~\cite{oskin2000hls,singh2018logic,yan2024wordlevel,fang2023r,moura2021lean}, leading to neuro-symbolic verification systems. Rather than using LLMs solely for assertion generation, future frameworks may combine LLM reasoning with theorem provers, symbolic proof engines, and golden reference models to automatically discover invariants, proof obligations, and semantic properties that are not explicitly encoded in the RTL. Such systems could shift the role of AI from generating assertions to assisting formal reasoning, moving verification from behavioral checking toward reasoning about the intended functionality of the design.
}

\section{Conclusion}
In this paper, we present AssertLLM-Agent, a self-improving agentic framework that advances LLM-based formal verification from assertion generation toward verification-quality improvement. The framework combines testplan writing, SVA generation, FPV-based evaluation, and trajectory-based skill learning to iteratively refine assertion suites and reuse verification experience across designs.
Experiments on 20 RTL designs show that AssertLLM-Agent improves verification quality beyond generating syntactically valid assertions. The key lesson is that verification closure depends not only on LLM generation capability, but also on formal-tool feedback, structured verification planning, and reusable verification skills.

\section{\new{Acknowledgment}}
\new{
The authors acknowledge the use of ChatGPT, a generative AI tool developed by OpenAI, for polishing the paper writing and improving the readability of this manuscript. The tool was not used to generate research ideas, technical methods, experimental results, or conclusions. The authors have reviewed and take full responsibility for all content in the manuscript.
}

\ifCLASSOPTIONcaptionsoff
  \newpage
\fi

\bibliographystyle{IEEEtran}
\bibliography{ref}

\vspace{-30pt}

\begin{IEEEbiography}[{\includegraphics[width=1in,height=1.25in, clip,keepaspectratio]{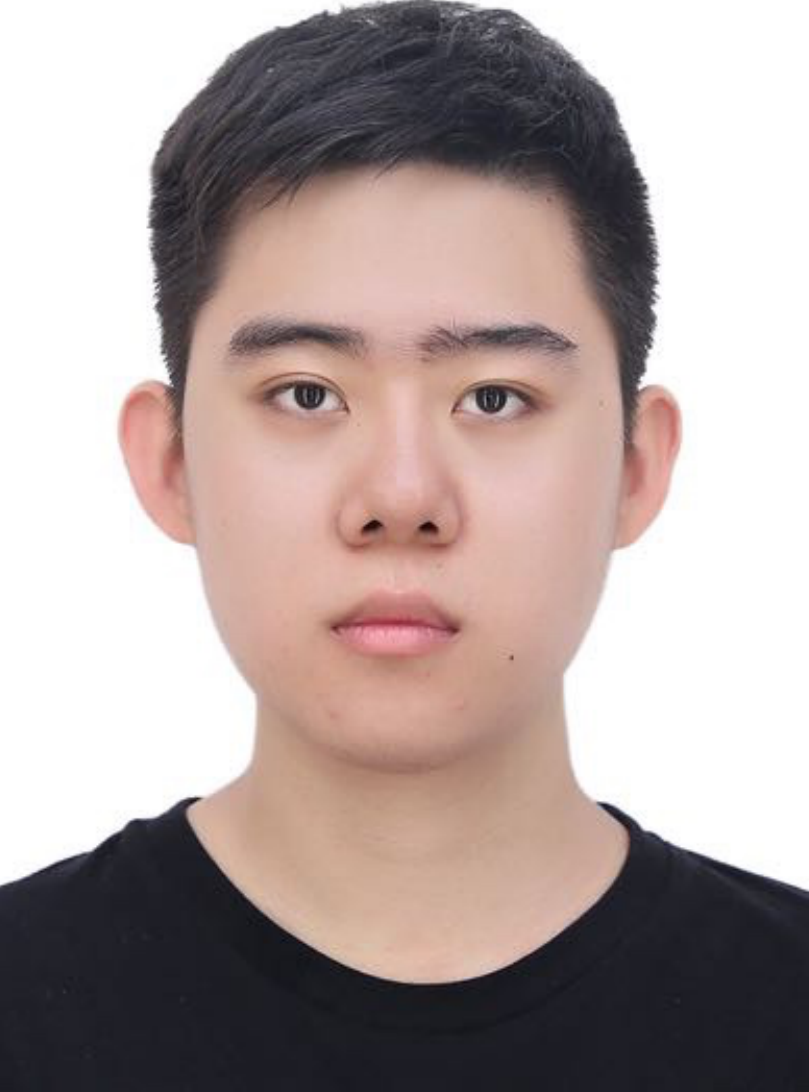}}]{Wenji Fang} received the B.Eng. degree from Nanjing University of Aeronautics and Astronautics, Nanjing, China, in 2021, and the M.Phil. degree in Microelectronics from the Hong Kong University of Science and Technology (Guangzhou), Guangzhou, China, in 2024.
He is currently a Ph.D. candidate in the Department of Electronic and Computer Engineering at the Hong Kong University of Science and Technology. 
His research focuses on AI for EDA, with particular interests in PPA modeling and optimization, as well as functional verification. He has received multiple awards in the EDA field, including the 2nd Place Award in the ACM SIGDA Student Research Competition 2025 and the inaugural LLM-Aided Design (LAD) Fellowship.
\end{IEEEbiography}

\begin{IEEEbiography}[{\includegraphics[width=1in,height=1.25in, clip,keepaspectratio]{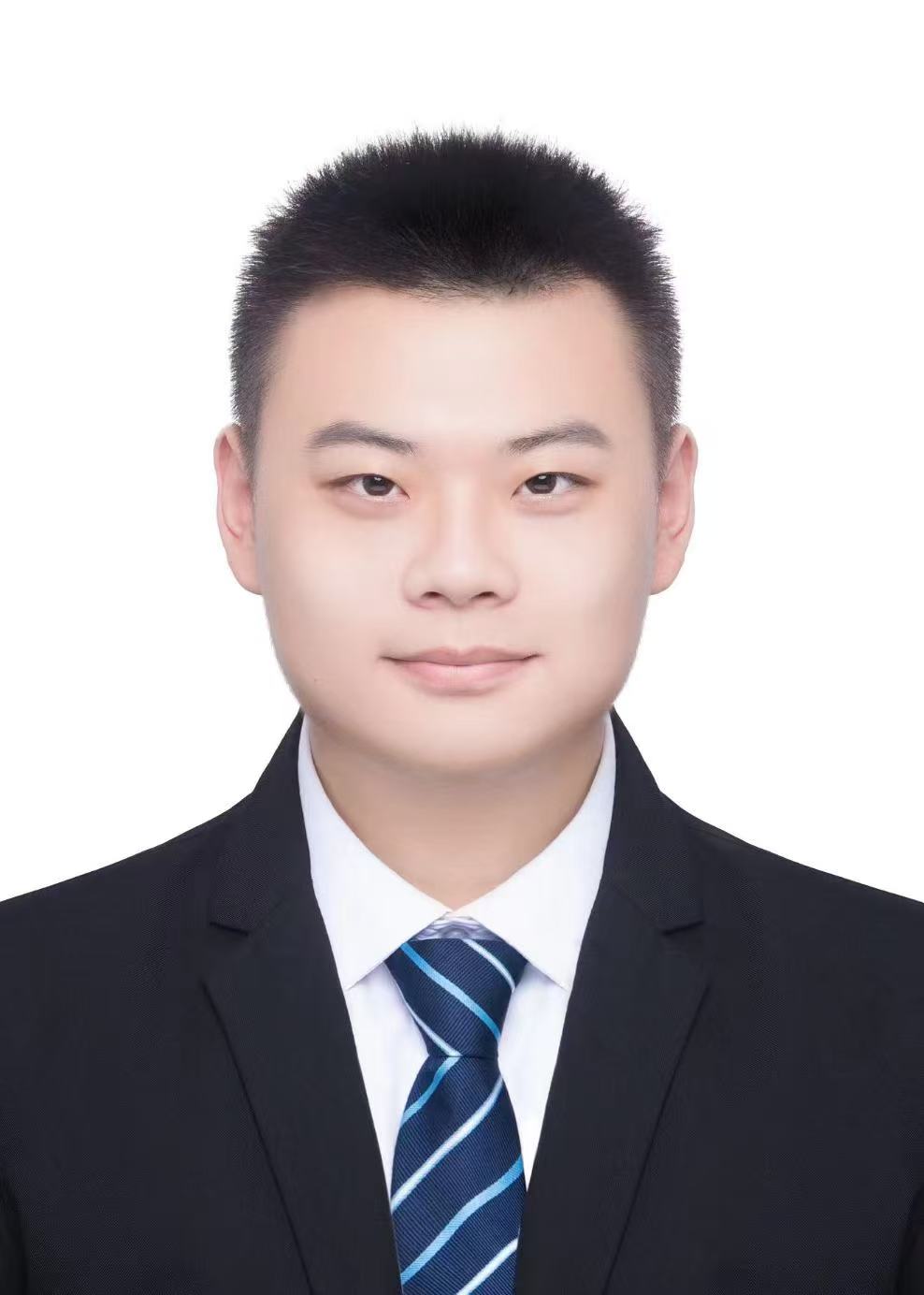}}]{Yuchao Wu} received the B.Eng. degree from Huazhong University of Science and Technology,
Wuhan, China, in 2023, and the M.Phil. degree in
Microelectronics from the Hong Kong University of Science and Technology (Guangzhou), Guangzhou, China, in 2025. He is currently a Ph.D. student in the Department of Electronic and Computer Engineering at the Hong Kong University of Science and Technology. His research interests include modeling and optimization of VLSI designs and machine learning-aided VLSI design.
\end{IEEEbiography}

\begin{IEEEbiography}[{\includegraphics[width=1in,height=1.25in, clip,keepaspectratio]{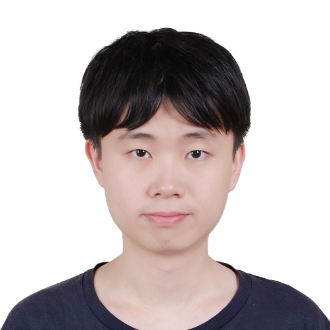}}]{Zhiyuan Yan}
received the B.Sc. degree in Electronic Information Science and Technology from Henan University, Kaifeng, China, in 2020, and the master's degree in Microelectronics from Nanyang Technological University, Singapore, in 2022. He is currently pursuing the Ph.D. degree with the Microelectronics Thrust, Hong Kong University of Science and Technology (Guangzhou), Guangzhou, China, advised by Prof. Hongce Zhang. His research lies in AI for EDA, especially machine learning-guided formal verification and SAT.
\end{IEEEbiography}

\begin{IEEEbiography}[{\includegraphics[width=1in,height=1.25in, clip,keepaspectratio]{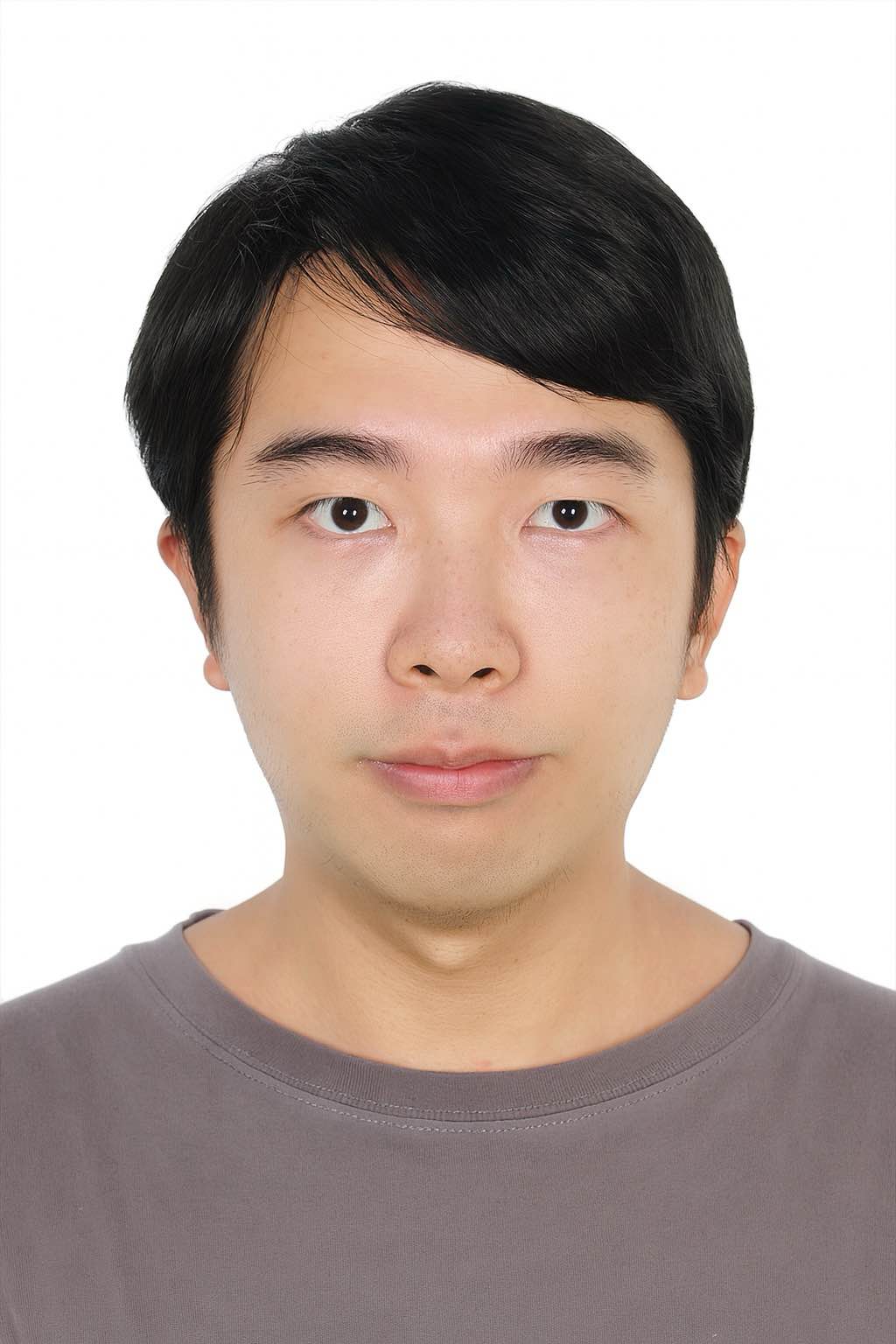}}]{Mengming Li}
is a Ph.D. candidate at the Electronic and Computer Engineering Department of the Hong Kong University of Science and Technology (HKUST), advised by Prof. Zhiyao Xie. Before joining HKUST, he received his Master’s degree at Zhejiang University, advised by Prof. Kai Bu, and his Bachelor’s degree from Guangdong Ocean University. He has authored multiple papers published in top-tier computer architecture conferences, including ISCA, MICRO, HPCA, and ASPLOS.
\end{IEEEbiography}

\begin{IEEEbiography}[{\includegraphics[width=1in,height=1.25in, clip,keepaspectratio]{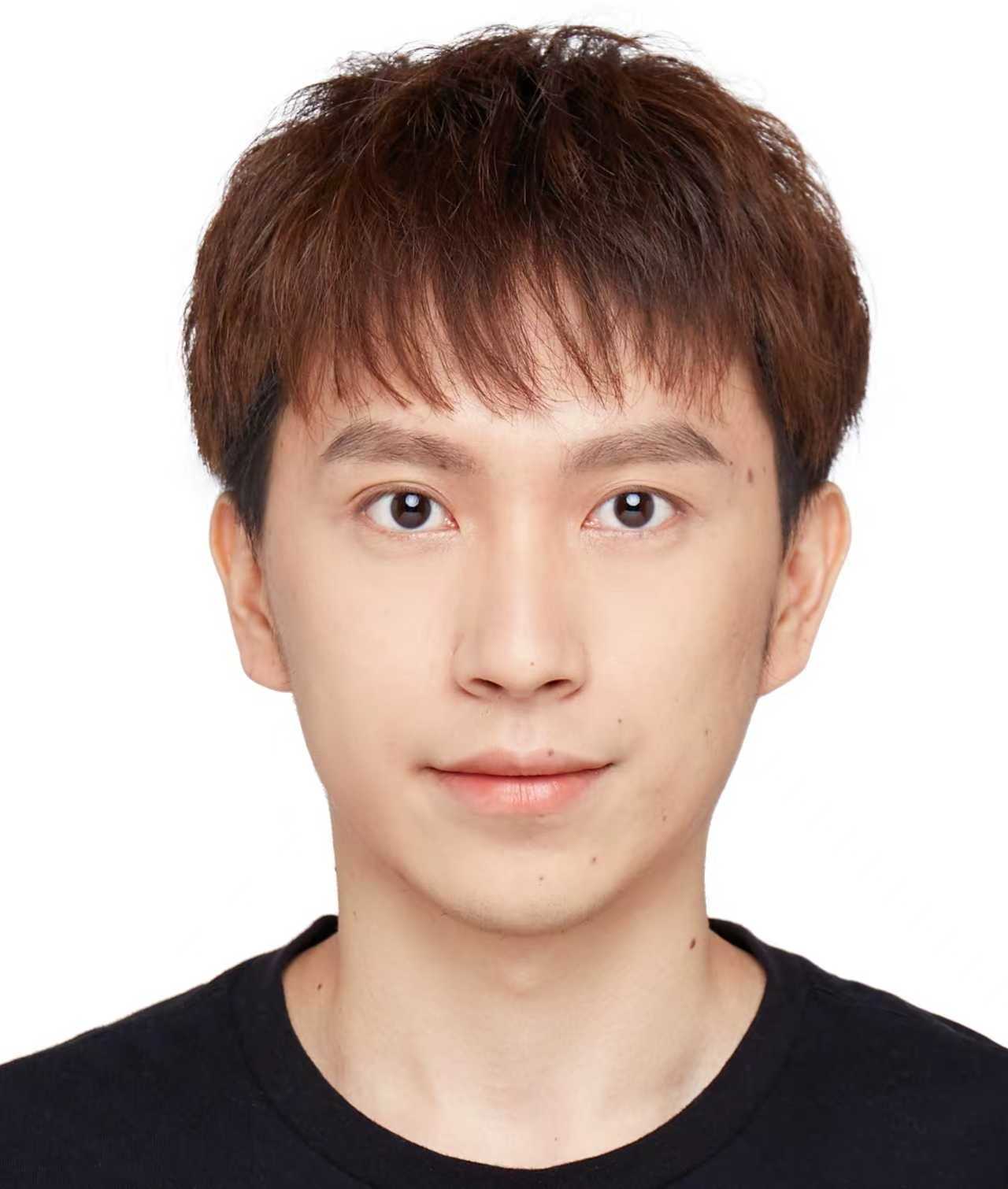}}]{Min Li}
received the B.E. degree from the Department of Electronic Engineering, Shanghai Jiao Tong University in 2018, and the Ph.D. degree from the Department of Computer
Science and Engineering, The Chinese University of
Hong Kong in 2023. He is currently a researcher in the
School of Integrated Circuit, Southeast University. His research interests include hardware formal verification and circuit representation learning.
\end{IEEEbiography}

\begin{IEEEbiography}[{\includegraphics[width=1in,height=1.25in, clip,keepaspectratio]{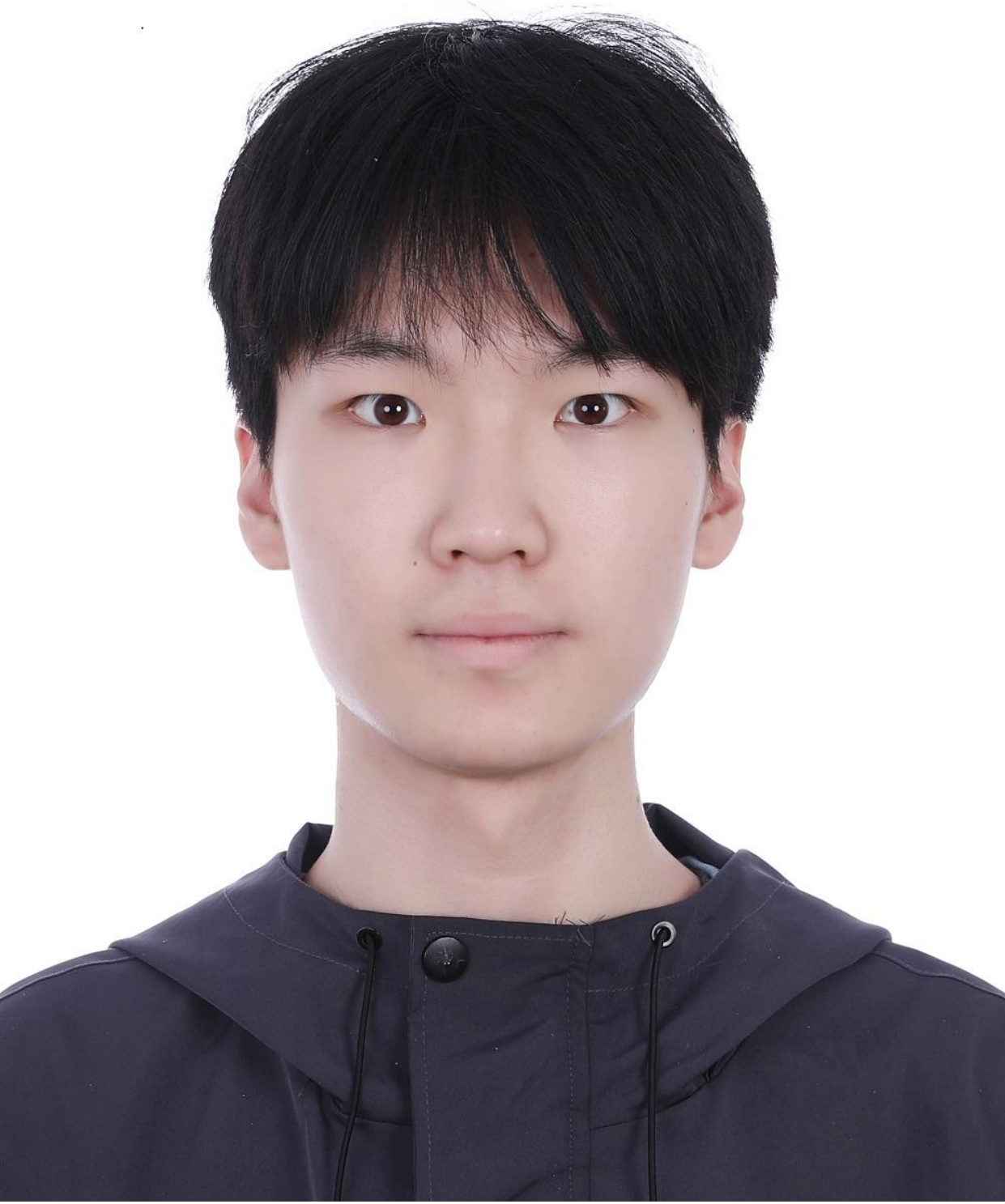}}]{Shang Liu}
received the B.E. degree in Automation Science and Electrical Engineering from Beihang University, Beijing, China, in 2023. He is currently pursuing the Ph.D. degree with the Department of Electronic and Computer Engineering, Hong Kong University of Science and Technology, Hong Kong. His research interests include agile VLSI design methodologies and Artificial Intelligence.
\end{IEEEbiography}

\begin{IEEEbiography}[{\includegraphics[width=1in,height=1.25in, clip,keepaspectratio]{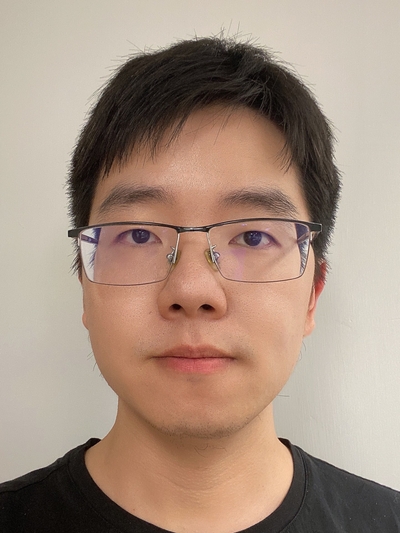}}]{Junxian He}
is an assistant professor in the Department of Computer Science and Engineering at the Hong Kong University of Science and Technology. He received his PhD degree in natural language processing from Carnegie Mellon University. His recent research focuses on long-horizon reasoning, planning, and evaluation of language agents.
\end{IEEEbiography}

\begin{IEEEbiography}[{\includegraphics[width=1in,height=1.25in, clip,keepaspectratio]{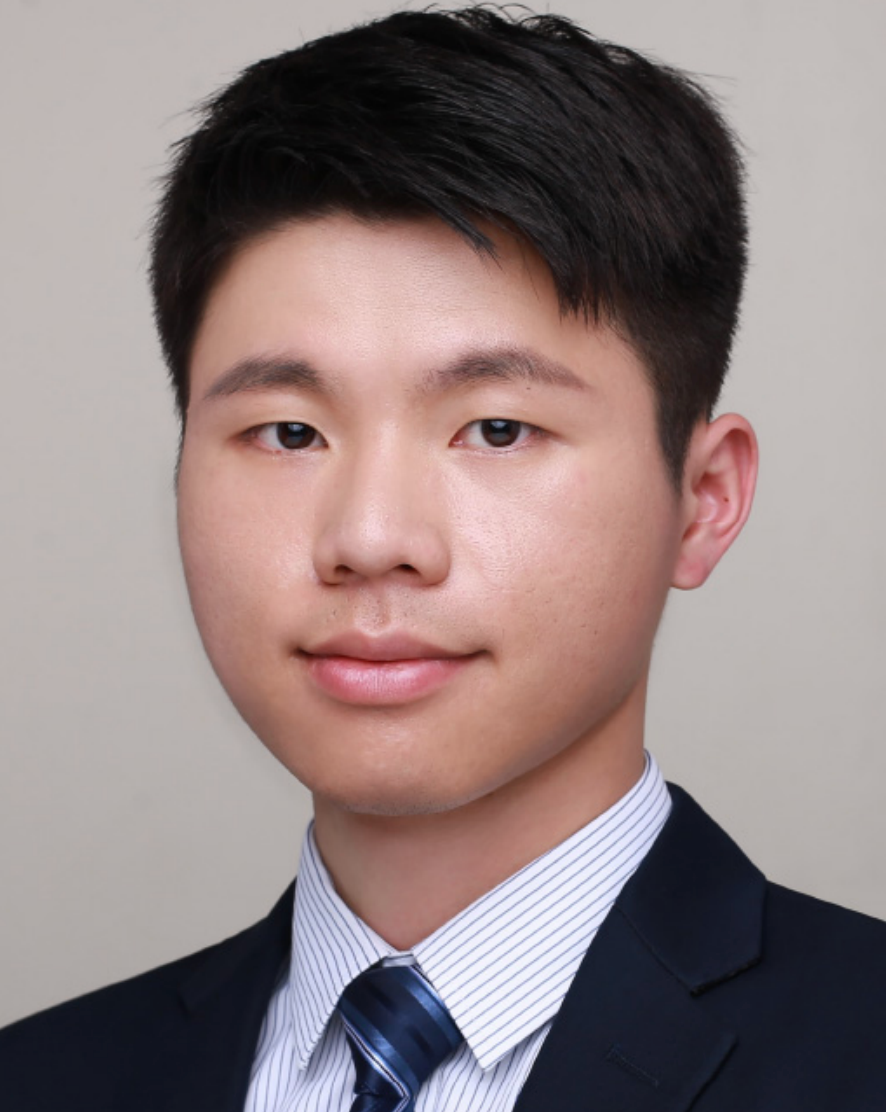}}]{Fengbin Tu} received the
B.S. degree from the School of Electronic Engineering, Beijing University of Posts and
Telecommunications, Beijing, China, in 2013,
and the Ph.D. degree from the Institute of
Microelectronics, Tsinghua University, Beijing, in
2019.

He is currently an Assistant Professor with the Department of Electronic and Computer
Engineering, and the Associate Director of the
Institute of Integrated Circuits and Systems, The
Hong Kong University of Science and Technology, Hong Kong, China. He
was a Postdoctoral Fellow with the AI Chip Center for Emerging Smart
Systems, Hong Kong, from 2022 to 2023, and a Postdoctoral Scholar with
the Scalable Energy-efficient Architecture Lab, the Department of Electrical
and Computer Engineering, University of California at Santa Barbara, Santa
Barbara, CA, USA, from 2019 to 2022. His research interests include AI chip,
computer architecture, reconfigurable computing, and computing-in-memory.
\end{IEEEbiography}



\begin{IEEEbiography}[{\includegraphics[width=1in,height=1.25in,clip,keepaspectratio]{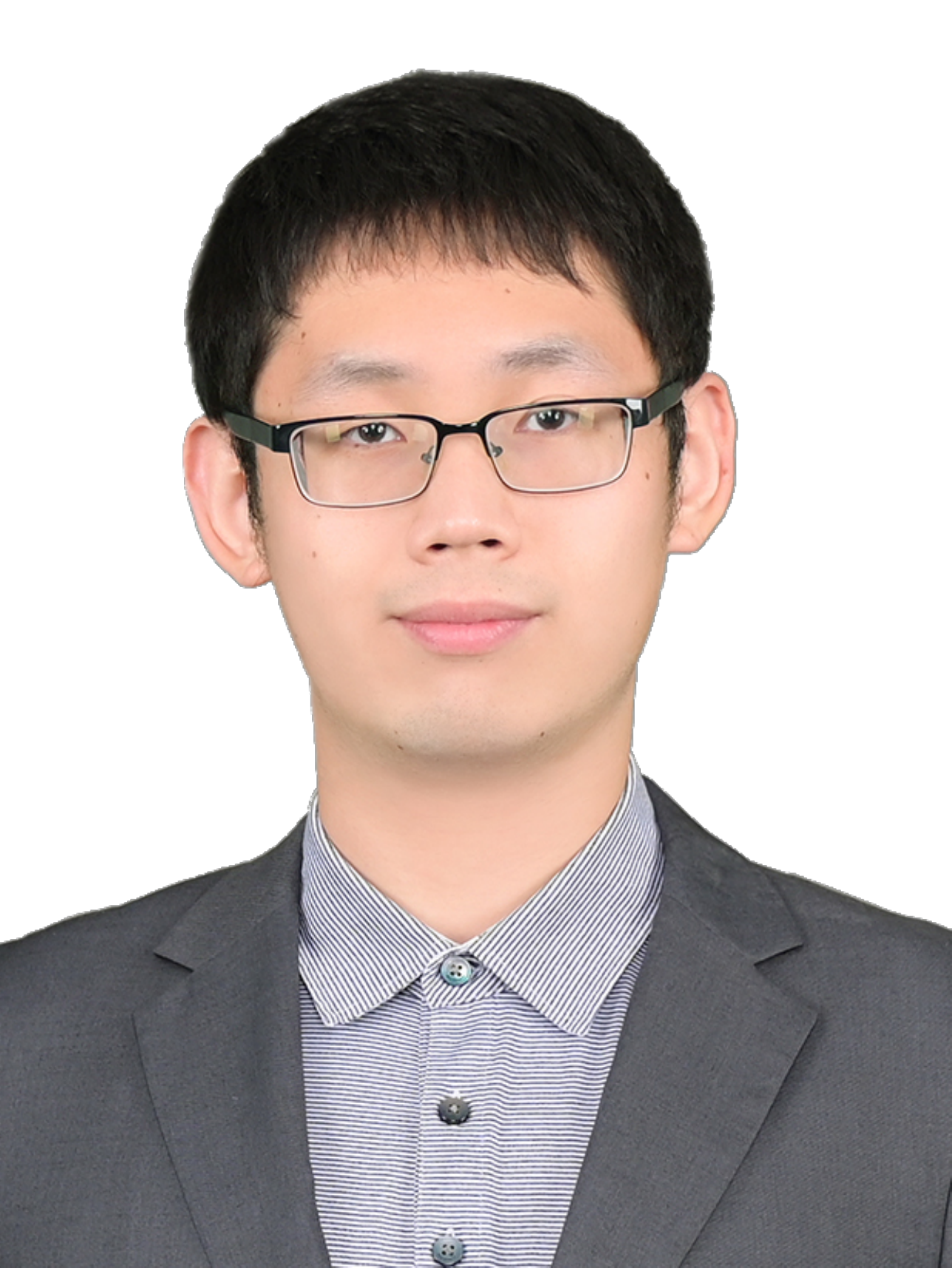}}]{Hongce Zhang}
(Member, IEEE) received the B.S. degree
in microelectronics from Shanghai Jiao Tong
University, Shanghai, China, in 2015, and the
Ph.D. degree from the Electrical and Computer
Engineering Department of Princeton University, NJ, USA, in 2021.

He is currently an Assistant Professor with the Microelectronics Thrust, Function Hub of Hong Kong University of Science and Technology (Guangzhou), Guangzhou, China, and is also affiliated with the Division of Emerging Interdisciplinary Areas (EMIA) of the Hong Kong University of Science and Technology, Clear Water Bay, Hong Kong SAR.
 His research interests
include formal verification and hardware model checking.
\end{IEEEbiography}

\begin{IEEEbiography}[{\includegraphics[width=1in,height=1.25in,clip,keepaspectratio]{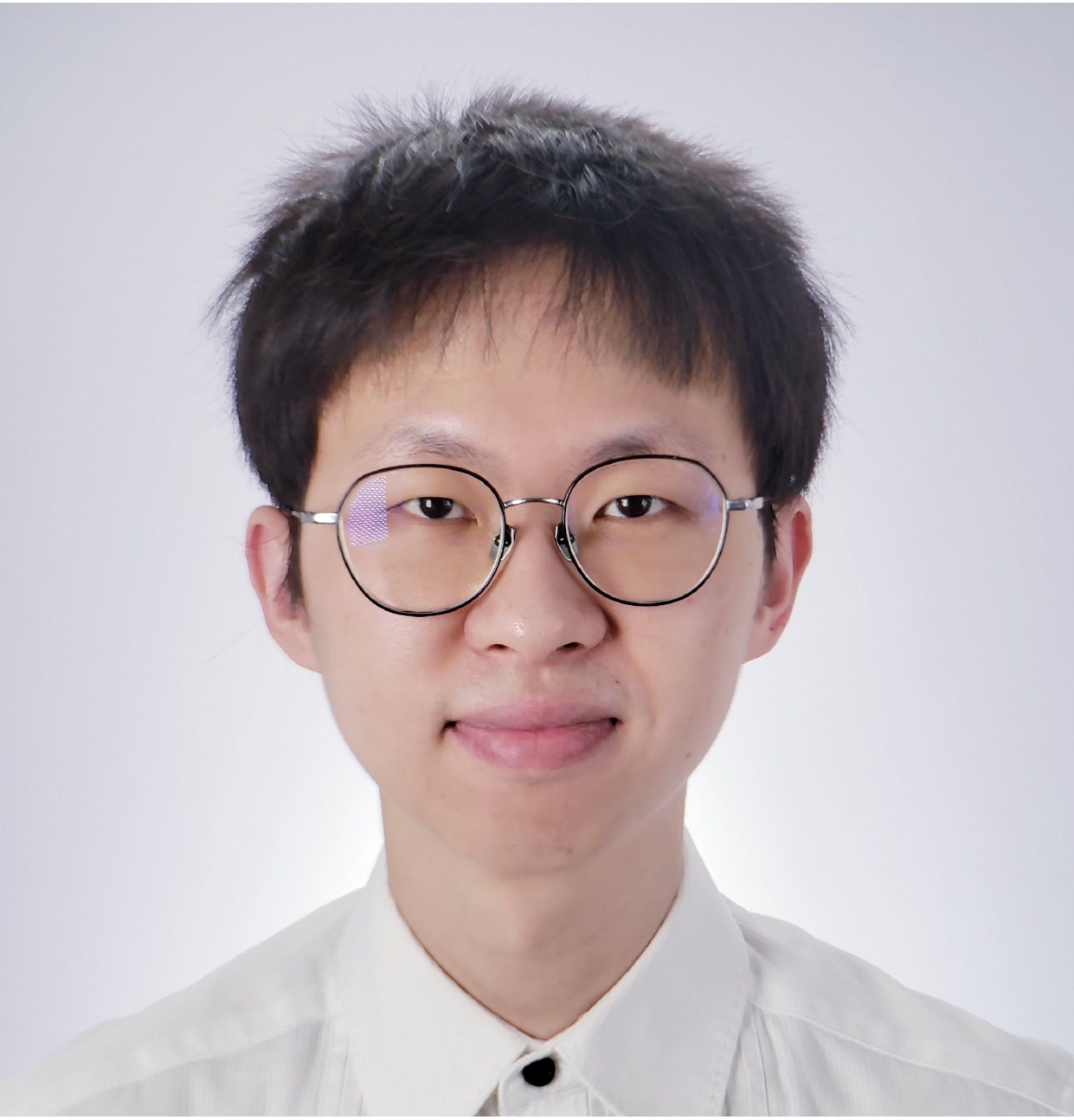}}]{Zhiyao Xie} is an Assistant Professor of the Department of Electronic and Computer Engineering (ECE) at the Hong Kong University of Science and Technology (HKUST). Zhiyao received his Ph.D. degree from Duke University in 2022 and B.Eng. from City University of Hong Kong in 2017. His research interests include machine learning algorithms for EDA and VLSI design. He has received multiple prestigious awards, including the IEEE/ACM MICRO 2021 Best Paper Award, ACM SIGDA SRF Best Research Poster Award 2022, ASP-DAC 2023 Best Paper Award, ACM Outstanding Dissertation Award in EDA 2023, EDAA Outstanding Dissertation Award 2023, and the 2023 Early Career Award from Hong Kong Research Grants Council (RGC).
\end{IEEEbiography}


\end{document}